\documentclass[
  reprint,
  aps,
  pra,
  superscriptaddress,
  amsmath,
  amssymb,
  floatfix
]{revtex4-2}

\usepackage{graphicx}
\usepackage{dcolumn}
\usepackage{bm}
\usepackage{braket}
\usepackage[colorlinks=true,
            linkcolor=blue,
            citecolor=blue,
            urlcolor=blue]{hyperref}
\usepackage{todonotes}

\begin{document}

\title{Phase-assisted control of entanglement dynamics
between two quantum dots coupled to a photonic
waveguide}

\author{Prakhar Singh}
\affiliation{Department of Physics, National Institute of Technology Calicut, Kozhikode-673601, India}

\author{Parvendra Kumar}
\email{parvendra@iitd.ac.in}
\affiliation{Optics and Photonics Centre, Indian Institute of Technology Delhi, Hauz Khas, New Delhi-110016, India}

\begin{abstract}
Controlled generation of entanglement between spatially
separated qubits is essential for quantum information
processing and distributed quantum computing. Here,
we numerically investigate the entanglement dynamics
of two spatially separated, two-level quantum dots
(QDs) coupled to a common optical waveguide. Starting
from both separable and entangled initial states, we
examine the interplay between dissipative and dispersive
coupling, propagation phase, mutual detuning, and
optical excitation conditions. For an excitation
initially localized on one of two resonant QDs,
purely dissipative coupling yields a maximum concurrence
of $0.371$, whereas purely dispersive coupling produces
an earlier but smaller maximum of $0.284$.
Under simultaneous pulsed excitation of both QDs,
we observe a pronounced asymmetry in entanglement
generation with respect to the sign of the mutual
detuning. For equal pulse areas of $\pi/3$ and a
relative laser phase of $-\pi/2$, reversing the
detuning from $+\Gamma$ to $-\Gamma$ reduces the
maximum concurrence from $0.143$ to
$7.35\times10^{-4}$, where $\Gamma$ is the individual
radiative decay rate. Our results
demonstrate that the relative phase and pulse areas
of the excitation fields provide an effective means
of controlling the generation, persistence, and
detuning selectivity of entanglement between
waveguide-coupled QDs.
\end{abstract}


\maketitle

\section{Introduction}\label{sec:levelI}

Controlled generation of entanglement between spatially
separated qubits is crucial for various applications in
quantum information, including two-qubit quantum gates,
quantum communication and quantum computing ~\cite{ref1,ref2,ref3,ref4,ref5}.
Two initially independent qubits can become entangled
during spontaneous emission. If the qubits emit into
a common optical mode, their radiation fields can
interfere. One collective excitation then decays rapidly,
while another can persist long after an isolated qubit
would have emitted~\cite{ref6,ref7}. The surviving
excitation can be shared coherently between the qubits.
At the same time, emission increases the probability of
finding both qubits in the ground state. These competing
processes determine how much entanglement survives in the ensemble-averaged two-qubit state

Tana\'{s} and Ficek~\cite{ref8} studied this competition
for two atoms in free space. They showed how collective
decay and dipole exchange affect concurrence and
negativity. A particularly sensitive test involves
states with two excitations. Entanglement may disappear
for a finite interval before returning~\cite{ref9},
or develop only after an initial delay~\cite{ref10}.
Distinguishing these processes requires knowledge of
the initial preparation and the populations left
after emission.

In a waveguide, the phase that light accumulates
between the emitters controls the balance between
coherent exchange and collective decay~\cite{ref11,ref12}.
Semiconductor quantum dots provide a setting in which
the radiative rates and deviations from identical
emission can be characterized independently
\cite{ref13,ref14}. Tiranov \emph{et al.}~\cite{ref15,ref16}
resolved superradiant and subradiant emission from two
distant quantum dots in a photonic crystal waveguide.
Their measurements provide coupling parameters and a
way to prepare the dots with a controlled relative
optical phase.

A central question is how the measured collective
dynamics translate into entanglement of the emitters,
particularly the interplay between the propagation
phase and relative phase of the excitation pulses
and varied pulse areas. We first vary the initial
state and the propagation phase separately. We then
the unequal radiative decay rates and distinguish
local dephasing during an emission event from frequency
drift between events. Finally, we vary the pulse area
and relative phase to determine when reversing the
detuning changes the two-dot entanglement. We show
that it is possible to control the entanglement
dynamics by controlling the relative phase and
pulse area.

\section{THEORETICAL MODEL}{\label{secII}}
\subsection{Master equation}
To investigate the entanglement dynamics following the excitation of single and both quantum dots, We numerically solve the master equation. It reads as ($\hbar=1$) ~\cite{ref15,ref16}.

\begin{equation}
\begin{aligned}
\dot{\rho} &=  -i[H,\rho]+\mathcal{L}_{\mathrm{coup}}[\rho] \\
&\quad +\mathcal{L}_{\mathrm{decay}}[\rho]
+\mathcal{L}_{\mathrm{deph}}[\rho].
\end{aligned}
\end{equation}
For QD1 and QD2, $m=1,2$. We set
$\sigma_m^-=\lvert g_m\rangle\langle e_m\rvert$,
$\sigma_m^+=(\sigma_m^-)^\dagger$,
$n_m=\sigma_m^+\sigma_m^-$, and
$\sigma_m^z=2n_m-I$. In the laser frame,
\begin{equation}
H=\sum_m\left[
\frac{\Delta_m}{2}\sigma_m^z
+\frac{\Omega_m(t)}{2}
\left(e^{i\theta_m}\sigma_m^+
+e^{-i\theta_m}\sigma_m^-\right)
\right].
\end{equation}
Here $\Delta_m$, $\Omega_m(t)$, and $\theta_m$ denote
the detuning, Rabi frequency, and drive phase at dot $m$.
The local terms are
\begin{align}
\mathcal{L}_{\mathrm{decay}}[\rho]
&= \sum_m \gamma_m^s \sigma_m^-\rho\sigma_m^+
\nonumber\\
&\quad -\frac{1}{2}\sum_m \gamma_m^s
\{n_m,\rho\}, \\
\mathcal{L}_{\mathrm{deph}}[\rho]
&= \frac{\gamma_d}{2}\sum_m
\left[\sigma_m^z\rho\sigma_m^z-\rho\right].
\end{align}
where $\gamma_m^s$ describes decay into side modes and
$\gamma_d\equiv\gamma_\phi$ is the pure dephasing rate
of each dot.
\subsection{Waveguide-mediated coupling and propagation phase}
The two dots couple to the same guided mode. We take equal coupling magnitudes for the two propagation directions and absorb local dipole phases into the transition operators. In the Markov approximation, the waveguide contribution and its coupling coefficients read as~\cite{ref16}
\begin{equation}
\begin{aligned}
\mathcal{L}_{\mathrm{coup}}[\rho]
&=-i\sum_{m,n}J_{mn}
[\sigma_n^+\sigma_m^-,\rho]\\
&\quad+\sum_{m,n}\Gamma_{mn}
\Big[
\sigma_m^-\rho\sigma_n^+\\
&\qquad-\frac{1}{2}
\{\sigma_n^+\sigma_m^-,\rho\}
\Big].
\end{aligned}
\label{eq:coupling}
\end{equation}

\begin{equation}
\begin{aligned}
\Gamma_{mn}
&= \frac{4\pi |g_{k_0,m}||g_{k_0,n}|}{v_g}
\operatorname{Re}\left\{e^{i\phi_{mn}}\right\}, \\
J_{mn}
&= \frac{2\pi |g_{k_0,m}||g_{k_0,n}|}{v_g}
\operatorname{Im}\left\{e^{i\phi_{mn}}\right\}.
\end{aligned}
\label{eq:coupling_coefficients}
\end{equation}
where $g_{k_0,m}$ couples the transition dipole of dot $m$
to the guided field at resonant wave number $k_0$, and
$v_g$ is the group velocity. A photon propagating between
the dots accumulates the phase
$\phi_{mn}=k_0|x_m-x_n|$.
The Markov approximation retains this phase and neglects
the propagation time compared with the evolution time
of the dots.

For $m=n$, Eq.~\eqref{eq:coupling_coefficients} gives
$J_{mm}=0$ and the guided decay rate
$\Gamma_{mm}=\gamma_m^{\mathrm{wg}}
=4\pi|g_{k_0,m}|^2/v_g$.
The total rate
$\Gamma_m=\gamma_m^{\mathrm{wg}}+\gamma_m^s$
includes side modes. The coupling efficiency is
$\beta_m=\gamma_m^{\mathrm{wg}}/\Gamma_m$.

For the dot pair, let $\phi=\phi_{12}$ and
$G=\sqrt{\beta_1\beta_2\Gamma_1\Gamma_2}$.
Taking the real and imaginary parts in
~\eqref{eq:coupling_coefficients} gives~\cite{ref15}
\begin{equation}
\Gamma_{12}=G\cos\phi,
\qquad
J_{12}=\frac{G}{2}\sin\phi.
\label{eq:dissipative_dispersive}
\end{equation}

\textit{Dissipative coupling} arises from interference
between the two emission pathways. For identical resonant
dots the symmetric and antisymmetric states decay at
rates $\Gamma+\Gamma_{12}$ and $\Gamma-\Gamma_{12}$ as shown in Appendix~\hyperref[app:A]{A}.
At $\phi=N\pi$, with integer $N$, $J_{12}=0$ and
$\Gamma_{12}=(-1)^N G$.
The coupling is purely dissipative. Changing $\phi$
from $0$ to $\pi$ interchanges the fast and slow states.

\textit{Dispersive coupling} transfers the excitation
coherently between $|eg\rangle$ and $|ge\rangle$.
For identical resonant dots it shifts the symmetric
and antisymmetric energies by $+J_{12}$ and $-J_{12}$,
respectively. At $\phi=(N+1/2)\pi$, $\Gamma_{12}=0$
and $J_{12}=(-1)^N G/2$.
The coupling is purely dispersive. Both states still
decay at the individual rate $\Gamma$.

Thus $\phi=0$ selects collective decay and
$\phi=\pi/2$ selects coherent exchange.
At $\phi=\pi/4$ both contribute, with
$\Gamma_{12}=2J_{12}=G/\sqrt{2}$.
The complex coupling is
\begin{equation*}
J_{12}-i\frac{\Gamma_{12}}{2}
=-i\frac{G}{2}e^{i\phi}.
\end{equation*}
With $J=J_{12}=J_{21}$, the coherent Hamiltonian
including the drive in Eq.~(2) is
\begin{equation}
H_{\mathrm{coh}}=H+J\left(
\sigma_1^+\sigma_2^-+\sigma_2^+\sigma_1^-
\right).
\label{eq:coherent_hamiltonian}
\end{equation}

We take $\Delta_{12}=\omega_1-\omega_2
=\Delta_1-\Delta_2$ and use the mean transition
frequency as the rotating-frame reference, so
$\Delta_1=-\Delta_2=\Delta_{12}/2$.
During excitation the laser phases are
$\theta_1=\theta$ and $\theta_2=0$.
Thus $\theta$ sets the preparation phase, while
$\phi$ fixes the waveguide coupling.

We combine both radiative channels in the matrix
$K_{mn}=\Gamma_{mn}+\delta_{mn}\gamma_m^s$.
Its diagonal entries are $\Gamma_1$ and $\Gamma_2$,
and $K_{12}=K_{21}=\Gamma_{12}$. Defining
\begin{equation}
\mathcal{D}_{mn}[\rho]
=\sigma_m^-\rho\sigma_n^+
-\frac{1}{2}\{\sigma_n^+\sigma_m^-,\rho\},
\label{eq:dissipator}
\end{equation}
we obtain the master equation used in the simulations,
\begin{equation}
\begin{aligned}
\dot{\rho}
&=-i[H_{\mathrm{coh}},\rho]
+\sum_{mn}K_{mn}\mathcal{D}_{mn}[\rho]\\
&\quad+\mathcal{L}_{\mathrm{deph}}[\rho].
\end{aligned}
\label{eq:master_equation}
\end{equation}

The dephasing term is given by Eq.~(4).
Each dissipator in Eq.~\eqref{eq:dissipator}
has zero trace. The bound
$|\Gamma_{12}|\leq\sqrt{\Gamma_1\Gamma_2}$
ensures that the eigenvalues of $K$ are nonnegative.

For Single QD excitation dynamics, we consider that after the pulse, $\Omega_m=0$ and neglect pure
dephasing $(\gamma_d=0)$. The undriven Hamiltonian
$H_0$ in Eq.~\eqref{eq:coherent_hamiltonian}
conserves excitation number. With exactly one
excitation initially, the only radiative transition
is to $|gg\rangle$. Define
\begin{equation*}
P_1=|eg\rangle\langle eg|+|ge\rangle\langle ge|,
\quad
\rho_1=P_1\rho P_1.
\end{equation*}
Each $\sigma_m^-$ maps this subspace to the ground
state or annihilates it. Thus the jump term in
Eq.~\eqref{eq:dissipator} obeys
\begin{equation*}
P_1\sigma_m^-\rho_1\sigma_n^+P_1=0.
\end{equation*}

The subscript 1 labels the excitation number.
There is no population in $|ee\rangle$ to feed
this block. The anticommutator survives because
$\sigma_n^+\sigma_m^-$ preserves excitation number.
Defining the radiative loss operator
$R=\sum_{mn}K_{mn}\sigma_n^+\sigma_m^-$
and multiplying Eq.~\eqref{eq:master_equation}
on the left and right by $P_1$, we obtain
\begin{equation}\dot{\rho}_1=-i[H_0,\rho_1]
-\frac{1}{2}(R\rho_1+\rho_1R).
\label{eq:reduced_master}
\end{equation}

Because $R=R^\dagger$, the terms acting on $\rho_1$
from the left combine into
$-i\mathcal{H}_{\mathrm{eff}}$ and those from
the right into $i\mathcal{H}_{\mathrm{eff}}^\dagger$.
Substituting $K_{mn}$ into
$\mathcal{H}_{\mathrm{eff}}=H_0-iR/2$
gives Eq.~(1) of ~\cite{ref15},
\begin{equation}
\begin{aligned}
\mathcal{H}_{\mathrm{eff}}
&=\sum_{m,n=1}^{2}
\left(J_{mn}-i\frac{\Gamma_{mn}}{2}\right)
\sigma_n^+\sigma_m^-\\
&\quad+\sum_{n=1}^{2}
\left(\Delta_n-i\frac{\gamma_n^s}{2}\right)
\sigma_n^+\sigma_n^-.
\end{aligned}
\label{eq:effective_hamiltonian}
\end{equation}

Writing $\rho$ for the unnormalized block $\rho_1$
in the next equation only, we recover Eq.~(S7)
of ~\cite{ref16},
\begin{equation}
\dot{\rho}=-i\left[
\mathcal{H}_{\mathrm{eff}}\rho
-\rho\mathcal{H}_{\mathrm{eff}}^\dagger
\right].
\label{eq:effective_evolution}
\end{equation}

In the ordered basis $(|eg\rangle,|ge\rangle)$,
Eq.~\eqref{eq:effective_hamiltonian} reads
\begin{equation*}
\mathcal{H}_{\mathrm{eff}}^{(1)}
=
\begin{pmatrix}
\Delta_1-i\Gamma_1/2 & J_{12}-i\Gamma_{12}/2\\
J_{12}-i\Gamma_{12}/2 & \Delta_2-i\Gamma_2/2
\end{pmatrix}.
\end{equation*}

For $U_{\mathrm{eff}}(t)
=\exp\left(-i\mathcal{H}_{\mathrm{eff}}^{(1)}t\right)$
the solution is
$\rho_1(t)=U_{\mathrm{eff}}(t)\rho_1(0)
U_{\mathrm{eff}}^\dagger(t)$.
Its trace is the probability that no photon has
been emitted. Eq.~\eqref{eq:reduced_master}
gives
$d\mathrm{Tr}\rho_1/dt=-\mathrm{Tr}(R\rho_1)$.
The lost probability appears in $|gg\rangle$,
so the unconditional state is
\begin{equation*}
\rho(t)=\rho_1(t)
+\left[1-\mathrm{Tr}\rho_1(t)\right]
|gg\rangle\langle gg|.
\end{equation*}

Normalizing $\rho_1$ alone would condition the
result on survival of the excitation. With a drive,
pure dephasing, or an initial double excitation,
we use ~\eqref{eq:master_equation}.
\subsection{Entanglement measures}
We use the ordered basis
$\{|gg\rangle,|ge\rangle,|eg\rangle,|ee\rangle\}$.
With $Y=\sigma_y\otimes\sigma_y$, let $\lambda_i$
be the square roots of the eigenvalues of
$\rho Y\rho^{*}Y$ in decreasing order.
The two-qubit concurrence~~\cite{ref8,ref17} is
\begin{equation}
\mathcal{C}=\max\{0,\lambda_1-\lambda_2
-\lambda_3-\lambda_4\}.
\label{eq:concurrence}
\end{equation}

For the eigenvalues $\mu_i$ of the partial transpose
$\rho^{T_1}$, the normalized negativity is
\begin{equation}
\mathcal{N}=-2\sum_{\mu_i<0}\mu_i
=\|\rho^{T_1}\|_1-1.
\label{eq:negativity}
\end{equation}

This is the convention of Ref.~~\cite{ref8}, twice the
negativity defined in Ref.~~\cite{ref18}. Both measures
range from zero for separable states to one
for a Bell state.

An X state has support only on the two diagonals
of the density matrix. Write its populations as
$p_{gg},p_{ge},p_{eg},p_{ee}$ and its coherences
as $w=\rho_{gg,ee}$ and $z=\rho_{ge,eg}$.
In this basis the two possible contributions are
\begin{align}
C_w &= 2\left(|w|-\sqrt{p_{ge}p_{eg}}\right),
\nonumber\\
C_z &= 2\left(|z|-\sqrt{p_{gg}p_{ee}}\right).
\label{eq:x_concurrence}
\end{align}

The concurrence is $\max(0,C_w,C_z)$~[3].
For any state we obtain its X part by the
parity average
\begin{equation}
\rho_X=\frac{\rho+P\rho P}{2},
\quad P=\sigma_z\otimes\sigma_z.
\label{eq:parity_average}
\end{equation}

Convexity and invariance under local unitaries
give $\mathcal{C}(\rho_X)\leq\mathcal{C}(\rho)$~\cite{ref19}.
This construction retains $w$ and $z$ and removes
coherences between states of opposite excitation
parity.

\section{Results and discussions}{\label{sec3}}
\subsection{ENTANGLEMENT DURING FREE DECAY}
\subsubsection{The role of the initial state}
We consider two two-level quantum dots, QD1 and QD2.
In the symmetric model, the dots have equal radiative
rates and coupling efficiency $\beta_1=\beta_2=0.855$ of their emission into the waveguide.
This efficiency is the mean of the two reported values,
0.88 and 0.83~\cite{ref10,ref11}. In Fig.~\ref{fig:1}(a), we assume that the QDs are initially prepared in the different Bell states and show the entanglement dynamics mediated by the waveguide coupling.
For the symmetric state, emission from QD1 and
emission from QD2 lead to the same final state.
Their amplitudes add in the waveguide and the excitation
leaves rapidly. In the antisymmetric state the
amplitudes cancel in the waveguide. Emission into other
modes still removes the excitation, but the
antisymmetric population decays about 13 times
more slowly. The measures separate as the ground state becomes
populated. When half of the original Bell population
survives, the concurrence is $0.5$ and the normalized
negativity is only $0.21$. This difference reflects
the greater sensitivity of negativity to ground-state
admixture in this decay process.

In Fig.~\ref{fig:1}(c), only QD1 is initially excited, and the two
dots are separable. The initial state $|eg\rangle$ can be
expressed as a coherent superposition of the symmetric and
antisymmetric states. Initially, their contributions to the
probability amplitude of $|ge\rangle$ cancel exactly.
However, the symmetric state decays faster than the
antisymmetric state, making this cancellation incomplete.
Consequently, coherence develops between $|eg\rangle$ and
$|ge\rangle$, leading to the generation of entanglement
even in the absence of coherent exchange coupling
($J=0$). The concurrence reaches a maximum of $0.371$
at $\Gamma t=1.49$, whereas the normalized negativity
reaches its maximum of $0.115$ earlier, at
$\Gamma t=1.10$. At longer times, the gradual decay of
the subradiant antisymmetric state leads to the loss of
entanglement, and both measures asymptotically approach
zero.
\subsubsection{Disappearance, revival, and delayed onset}
\begin{figure*}[!t]
\centering
\includegraphics[width=\textwidth]{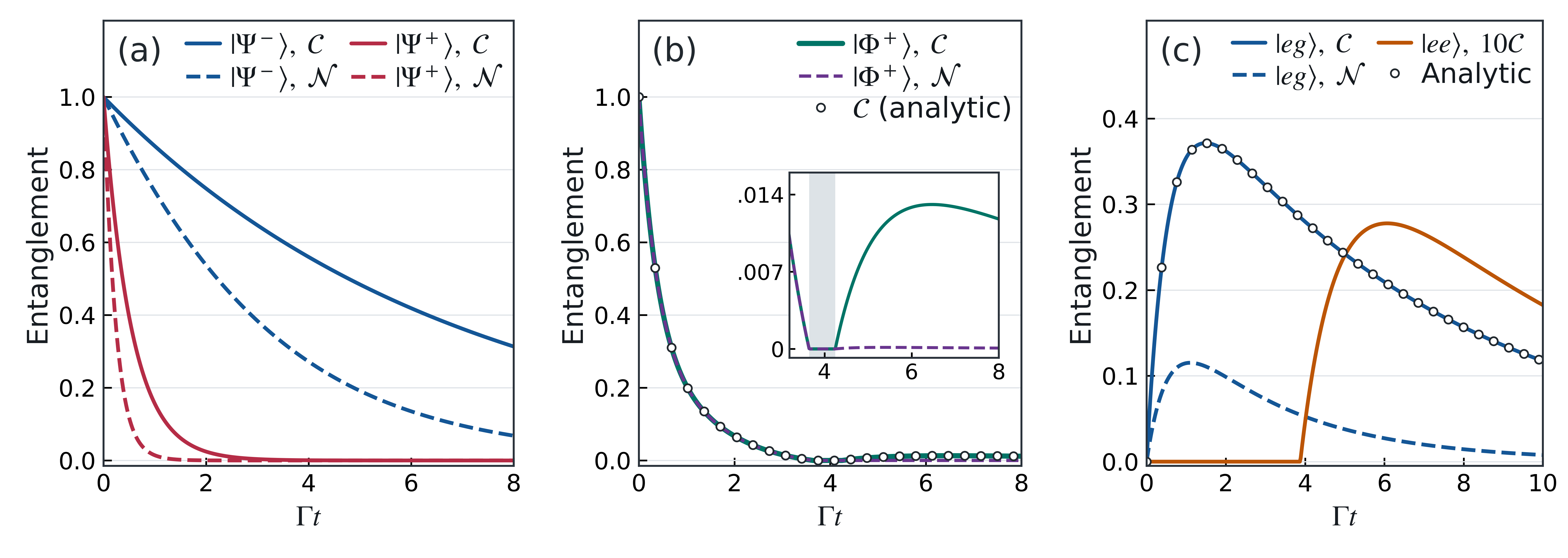}
\caption{Free decay with $\Gamma_1=\Gamma_2=\Gamma$,
$\beta_1=\beta_2=0.855$, $\phi=0$, $\Gamma_{12}=0.855\Gamma$ and $\Delta_{12}=\gamma_{\phi}=\sigma_{\mathrm{sd}}=0$.
Panels (a) and (b) show the entanglement dynamics over $0\leq\Gamma t\leq8$.
Solid and dashed curves show concurrence and normalized
negativity. (a) Single-excitation Bell states
$|\Psi^{\pm}\rangle$. (b) The state $|\Phi^{+}\rangle$.
Shading marks the separable interval. (c) Initial states
$|eg\rangle$ and $|ee\rangle$. The orange curve shows ten times the concurrence
for $|ee\rangle$. Open circles show the analytical results given in
Appendix~\hyperref[app:A]{A},~\eqref{eq:ivA6} and~\eqref{eq:ivA13}.}
\label{fig:1}
\end{figure*}

In Fig.~\ref{fig:1}(b), the two dots are initially prepared in the
maximally entangled Bell state
$|\Phi^{+}\rangle=(|gg\rangle+|ee\rangle)/\sqrt{2}$.
The initial entanglement originates from the coherence
between the ground state $|gg\rangle$ and the doubly
excited state $|ee\rangle$. Spontaneous emission gradually
weakens this coherence, while simultaneously generating
coherence between the single-excitation states
$|eg\rangle$ and $|ge\rangle$. At $\Gamma t=3.65$, the
initial coherence becomes insufficient to sustain
entanglement, and both concurrence and normalized
negativity vanish, marking entanglement sudden death.

The two dots remain separable for
$3.65<\Gamma t<4.25$. Since the symmetric state decays
more rapidly than the antisymmetric state, the subsequent
dynamics is dominated by the slowly decaying subradiant
state. The coherence between $|eg\rangle$ and
$|ge\rangle$ associated with this state leads to
entanglement revival at $\Gamma t=4.25$. The revived
concurrence reaches a maximum of only $0.013$ at
$\Gamma t=6.47$, owing to the substantial radiative
loss that occurs before the revival.

For the initially doubly excited state $|ee\rangle$,
shown by the orange curve in Fig.~\ref{fig:1}(c), the two dots
are initially separable. The first spontaneous emission
can generate coherence between $|eg\rangle$ and
$|ge\rangle$ through the indistinguishable emission
pathways of the two dots. However, this coherence is
initially insufficient to generate entanglement.
The difference in the decay rates of the symmetric
and antisymmetric states eventually leads to
entanglement generation at $\Gamma t=3.88$.
The unscaled concurrence reaches a maximum of $0.028$
at $\Gamma t=6.07$. This phenomenon is known as
entanglement sudden birth, in contrast to the
entanglement revival observed in Fig.~\ref{fig:1}(b).

\subsubsection{Propagation phase and collective emission}

\begin{figure*}[!t]
\centering
\includegraphics[width=\textwidth]{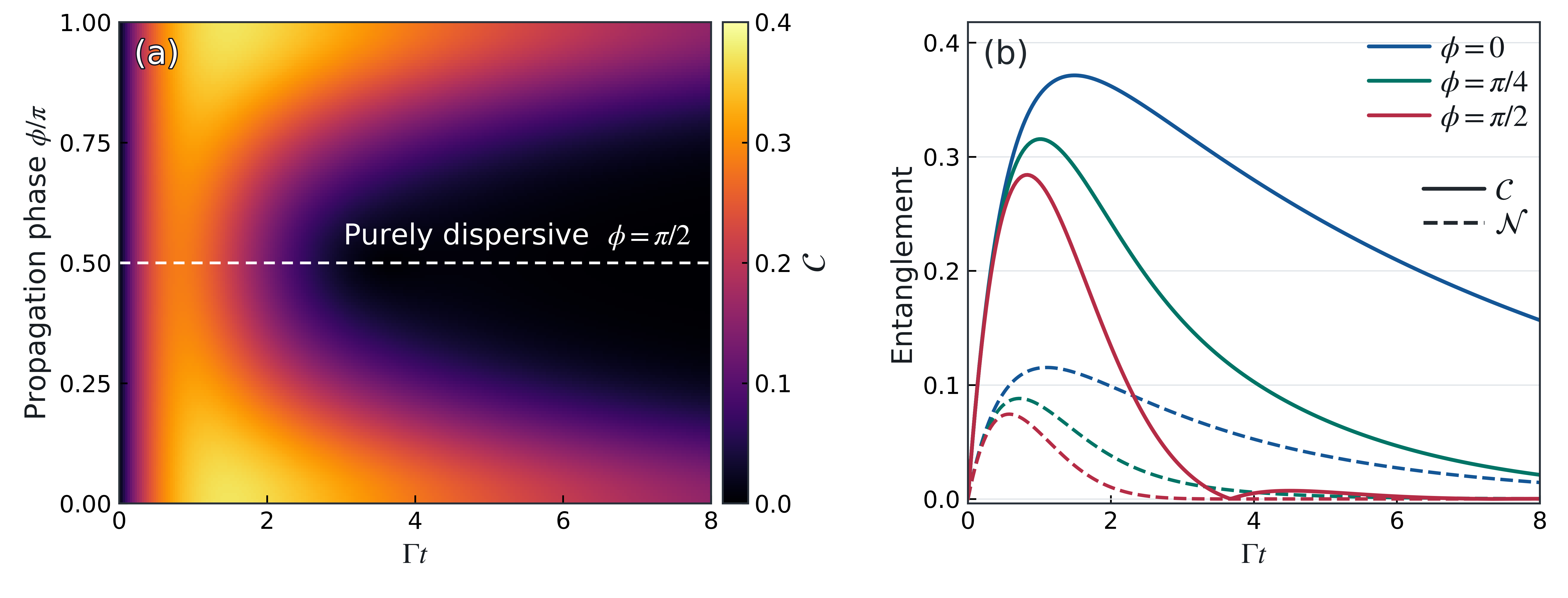}
\caption{Phase dependence after preparing $|eg\rangle$ with
the drive off, $\Gamma_1=\Gamma_2=\Gamma$,
$\beta_1=\beta_2=0.855$ and
$\Delta_{12}=\gamma_{\phi}=\sigma_{\mathrm{sd}}=0$.
Here $\Gamma_{12}=0.855\Gamma\cos\phi$ and
$J=0.4275\Gamma\sin\phi$. 
(a) Concurrence as a function of propagation phase and $\Gamma t$.
The dashed line marks $\phi=\pi/2$.
(b) Concurrence (solid) and normalized negativity (dashed)
at $\phi=0,\pi/4,\pi/2$.}
\label{fig:2}
\end{figure*}

Figure~\ref{fig:2} illustrates the influence of the
propagation phase $\phi$ on entanglement generation
following the excitation of QD1 alone. The propagation
phase controls the relative strengths of dissipative
and dispersive coupling through the relations
$\Gamma_{12}=\beta\Gamma\cos\phi$ and
$J=(\beta\Gamma/2)\sin\phi$, respectively, while
the waveguide coupling efficiency remains fixed.

At $\phi=0$, the interaction is purely dissipative
($J=0$), and entanglement arises from the difference
in the decay rates of the symmetric and antisymmetric
states. The symmetric state undergoes superradiant
decay, whereas the antisymmetric state exhibits
subradiant decay. At $\phi=\pi$, the sign of
$\Gamma_{12}$ reverses, interchanging the superradiant
and subradiant roles of the two collective states.
Since the initial state $|eg\rangle$ is an equal
superposition of the symmetric and antisymmetric
states, this interchange leaves the concurrence
unchanged. This explains the two bright regions
at opposite boundaries of Fig.~\ref{fig:2}(a).

At $\phi=\pi/2$, the collective decay rate vanishes
($\Gamma_{12}=0$), and the interaction becomes purely
dispersive. Both collective states decay at the
individual radiative rate $\Gamma$. The coherent
exchange interaction generates a superposition of
$|eg\rangle$ and $|ge\rangle$, resulting in
entanglement between the two QDs. In this case,
the concurrence evolves as [see Appendix~\ref{app:B}.1]
\begin{equation}
\mathcal{C}(t)=e^{-\Gamma t}
\left|\sin(2Jt)\right|.
\label{eq:18}
\end{equation}

The oscillatory behavior of the concurrence originates
from the coherent exchange of excitation between the
two QDs. At $\Gamma t=3.67$, the surviving excitation
is completely transferred from QD1 to QD2, and the
concurrence vanishes. Subsequent coherent exchange
leads to the reappearance of entanglement. However,
continuous radiative losses strongly suppress the
second maximum, which reaches only $0.007$.

Table~\ref{tab:phases} compares the entanglement
dynamics for $\phi=0$, $\pi/4$, and $\pi/2$.
Purely dispersive coupling produces the earliest
concurrence maximum, whereas purely dissipative
coupling yields the highest concurrence and the
longest persistence of entanglement. At
$\phi=\pi/4$, both coupling mechanisms contribute
to the dynamics. Coherent exchange accelerates
the initial generation of entanglement, while the
reduction in collective decay weakens the
subradiant protection.
\begin{table}[!t]
\centering
\caption{Comparison of entanglement dynamics for different
propagation phases following the excitation of QD1 alone.
Here, $\Gamma t_{\mathrm{peak}}$ denotes the time of the
first concurrence maximum. $\mathcal{C}_{\max}$ and
$\mathcal{N}_{\max}$ represent the independently
maximized concurrence and normalized negativity,
respectively. $\mathcal{C}_{\mathrm{int}}(8)$ denotes
the integrated concurrence over eight radiative
lifetimes.}
\label{tab:phases}
\small
\renewcommand{\arraystretch}{1.3}
\setlength{\tabcolsep}{3pt}
\begin{tabular*}{\columnwidth}
{@{\extracolsep{\fill}}ccccc@{}}
\hline\hline
$\phi$ &
$\Gamma t_{\mathrm{peak}}$ &
$\mathcal{C}_{\max}$ &
$\mathcal{N}_{\max}$ &
$\mathcal{C}_{\mathrm{int}}(8)$ \\
\hline
$0$     & 1.491 & 0.3713 & 0.1152 & 2.098 \\
$\pi/4$ & 1.012 & 0.3155 & 0.0881 & 1.043 \\
$\pi/2$ & 0.827 & 0.2841 & 0.0744 & 0.519 \\
\hline\hline
\end{tabular*}
\end{table}

A particularly significant difference appears in
the integrated concurrence. At $\phi=0$, the peak
concurrence is approximately $31\%$ higher than
that at $\phi=\pi/2$, whereas the integrated
concurrence over eight radiative lifetimes is
approximately four times larger. This enhancement
originates from the prolonged coherence associated
with the subradiant state.

Interestingly, the initial growth of concurrence
is nearly identical for all three propagation phases.
This behavior follows from the short-time
approximation [see Appendix~\ref{app:B}.2]
\begin{equation}
\mathcal{C}(t)\simeq
\sqrt{\Gamma_{12}^{2}+4J^{2}}\,t
=\beta\Gamma t,
\label{eq:19}
\end{equation}
which is independent of the propagation phase.
Consequently, the long-time entanglement dynamics
provides a more sensitive means of distinguishing
between dissipative and dispersive coupling.
The weak secondary maximum at $\phi=\pi/2$ may,
however, be difficult to resolve experimentally
owing to its small magnitude.

For an initially prepared Bell state, the situation
is different because only one collective mode is
excited. Changing the propagation phase from $0$
to $\pi$ therefore switches the decay of a given
Bell state between the superradiant and subradiant
regimes, substantially modifying its entanglement
lifetime.

\begin{figure*}[!t]
\centering
\includegraphics[width=\textwidth]{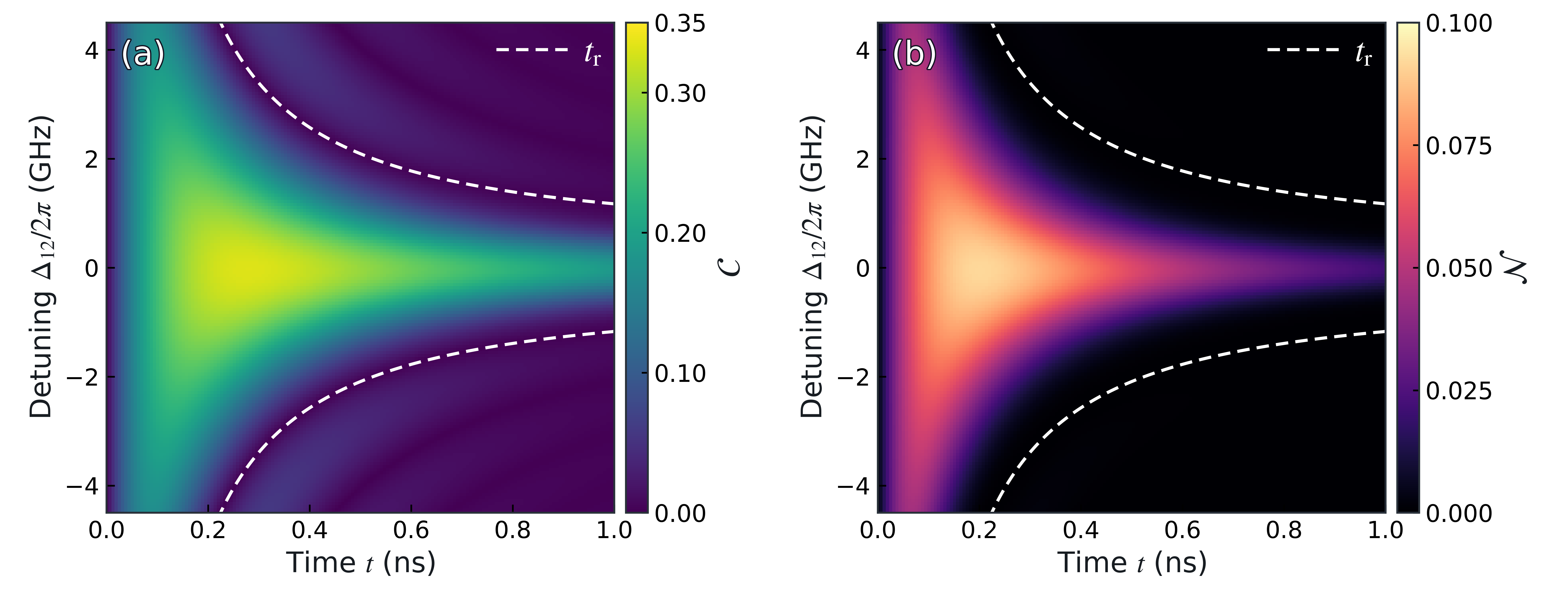}
\caption{Free decay from $|eg\rangle$ for the fitted pair.
The rates $(\Gamma_1,\Gamma_2,\Gamma_{12},J)/(2\pi)
=(0.79,0.73,0.61,0.03)~\mathrm{GHz}$ are fixed directly.
The stored values $(\beta_1,\beta_2)=(0.88,0.83)$ and
$\phi=0$ do not set these couplings. Here
$\gamma_{\phi}=\sigma_{\mathrm{sd}}=0$.
(a) Concurrence and (b) normalized negativity for
160 detunings $\Delta_{12}/(2\pi)$ from $-4.5$ to
$4.5~\mathrm{GHz}$ and 160 times from $0$ to
$1~\mathrm{ns}$. Dashed curves mark the first return
to QD1 for equal rates and $J=0$.}
\label{fig:3}
\end{figure*}

\subsubsection{Detuning and unequal radiative rates}

We next investigate the influence of mutual detuning
on the entanglement dynamics of two QDs with unequal
radiative rates and a finite exchange interaction, while
the mutual detuning
$\Delta_{12}=\omega_1-\omega_2$ is varied.

Figure~\ref{fig:3} shows a broad region of appreciable
entanglement around resonance, accompanied by weaker
secondary bands at larger detunings. These bands
shift toward shorter interaction times as the
magnitude of the detuning increases.

At resonance ($\Delta_{12}=0$), the absence of
detuning-induced phase evolution allows destructive
interference between the emission pathways of the
two QDs to persist for a longer duration. This
suppression of collective emission favors the
preservation of entanglement. The maximum
concurrence is $0.332$ at $t=0.279~\mathrm{ns}$,
whereas the normalized negativity reaches its
maximum value of $0.092$ at $t=0.202~\mathrm{ns}$.
The earlier maximum of negativity is consistent
with the behavior observed for the symmetric
pair in Fig.~\ref{fig:1}(c).

A finite detuning introduces a time-dependent
relative phase between the transition dipoles of
the two QDs. Consequently, a configuration that
initially supports destructive interference can
evolve into one that favors constructive
interference. This reduces the effectiveness of
subradiant protection and accelerates radiative
decay. As the magnitude of the detuning increases,
both concurrence and normalized negativity reach
their first maxima at earlier times, with
progressively smaller peak values.

\subsubsection{Origin of the secondary bands}

To understand the physical origin of the secondary
bands in Fig.~\ref{fig:3}, we first consider a
reference system consisting of two QDs with
identical radiative rates and purely dissipative
coupling ($J=0$). For $|\Delta_{12}|<|\Gamma_{12}|$, the two
collective modes exhibit distinct decay rates,
and the excitation evolves without oscillatory
exchange between the QDs. This corresponds to
the overdamped regime. When $|\Delta_{12}|>|\Gamma_{12}|$, the detuning
induces oscillatory dynamics characterized by
the effective angular frequency
\begin{equation}
\Omega_{\mathrm{osc}}=
\sqrt{\Delta_{12}^{2}-\Gamma_{12}^{2}}.
\end{equation}
This corresponds to the underdamped regime. For the
collective decay rate considered here, the transition
between the two regimes occurs at
$|\Delta_{12}|/(2\pi)=0.61~\mathrm{GHz}$. In the underdamped regime, the excitation undergoes
damped oscillations between the two QDs. Starting
from the initial state $|eg\rangle$, the excitation
probability of QD2 periodically vanishes, leaving the
surviving excitation entirely localized in QD1.
At these instants, the coherence between $|eg\rangle$
and $|ge\rangle$ vanishes, and the two QDs become
separable. The earliest nonzero time at which this
occurs is given by
\begin{equation}
t_r=\frac{2\pi}{\Omega_{\mathrm{osc}}}
=\frac{2\pi}{\sqrt{\Delta_{12}^{2}-\Gamma_{12}^{2}}}.
\label{eq:return_time}
\end{equation}

The white dashed curves in Fig.~\ref{fig:3} indicate
the time at which the concurrence first vanishes
after its initial growth in the reference system.
As the absolute detuning increases, the oscillation
frequency increases and $t_r$ decreases, explaining
the curvature of the secondary bands. For the fitted
QD pair, the unequal radiative decay rates and finite
coherent exchange coupling prevent complete
relocalization of the surviving excitation in QD1.
Consequently, the concurrence exhibits local minima
followed by partial revivals, giving rise to the
weaker secondary bands observed in Fig.~\ref{fig:3}.

\begin{figure*}[!t]
\centering
\includegraphics[width=\textwidth]{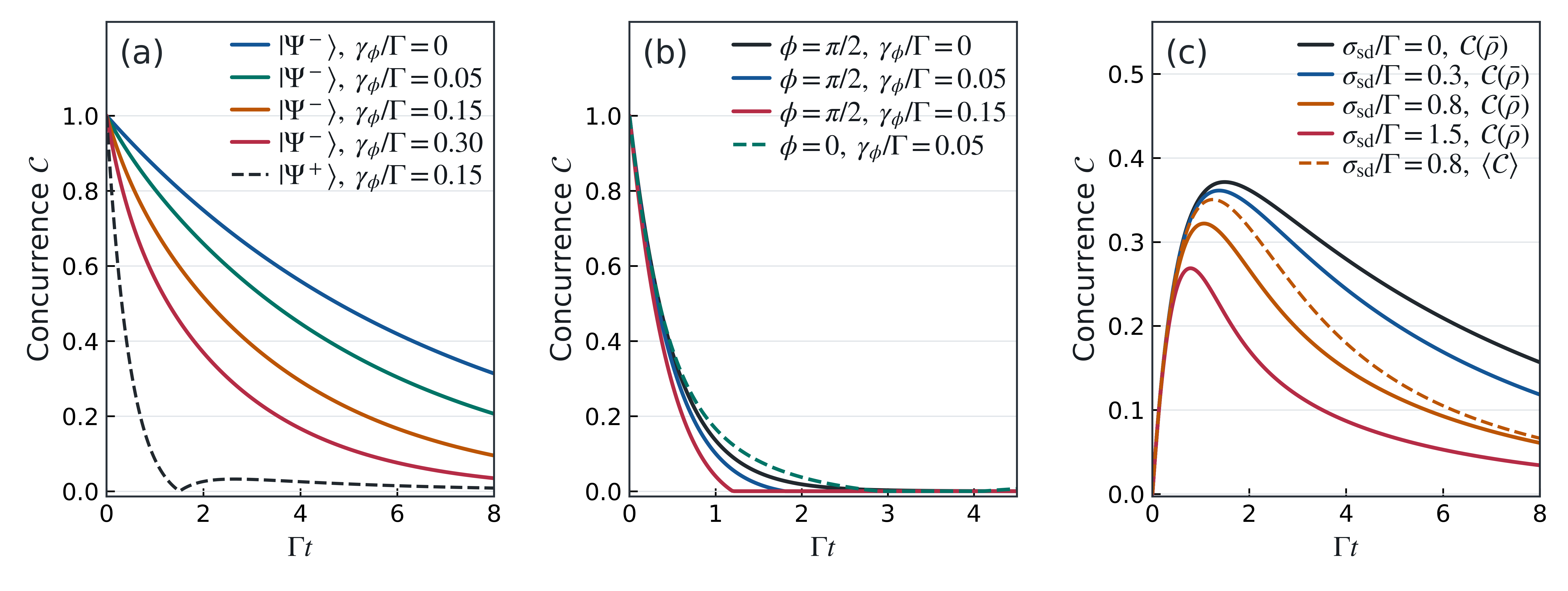}
\caption{Free decay with $\Gamma_1=\Gamma_2=\Gamma$,
$\beta_1=\beta_2=0.855$, zero mean detuning and $0\leq\Gamma t\leq8$. The couplings
$(\Gamma_{12},J)/\Gamma$ are $(0.855,0)$ at $\phi=0$
and $(0,0.4275)$ at $\phi=\pi/2$.
(a) At zero phase, $|\Psi^{-}\rangle$ evolves with
$\gamma_{\phi}/\Gamma=0,0.05,0.15,0.30$.
The dashed $|\Psi^{+}\rangle$ trace uses $0.15$.
(b) For $|\Phi^{+}\rangle$, solid curves use $\phi=\pi/2$
and $\gamma_{\phi}/\Gamma=0,0.05,0.15$.
The dashed curve uses $\phi=0$ and $0.05$.
(c) For $|eg\rangle$ at zero phase and zero dephasing,
$\sigma_{\mathrm{sd}}/\Gamma=0,0.3,0.8,1.5$.
The dashed line averages concurrences at width $0.8\Gamma$.
Solid curves give the concurrence of the averaged state
using 25 nodes for nonzero widths.}
\label{fig:4}
\end{figure*}

\begin{figure*}[!t]
\centering
\includegraphics[width=\textwidth]{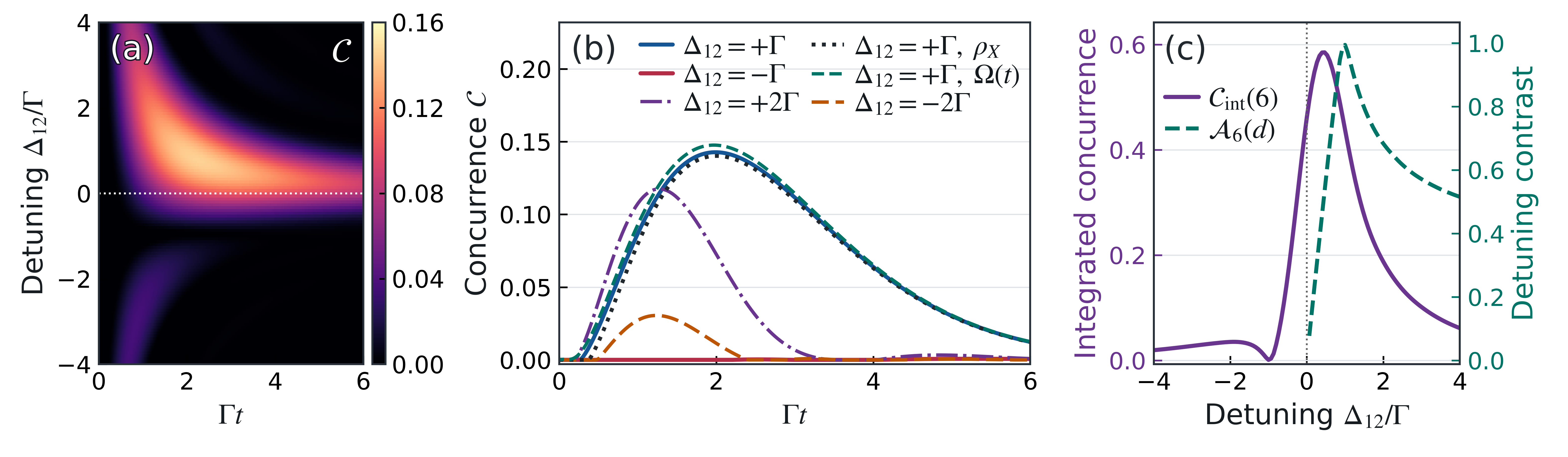}
\caption{Two pulses applied to $|gg\rangle$ with
$\Theta_1=\Theta_2=\pi/3$, $\theta=-\pi/2$ and $\phi=0$.
Here $\Gamma_1=\Gamma_2=\Gamma$, $\beta_1=\beta_2=0.855$,
$\Gamma_{12}=0.855\Gamma$ and
$J=\gamma_{\phi}=\sigma_{\mathrm{sd}}=0$.
(a) Concurrence at detunings $-4\leq d\leq4$ and times over
$0\leq\Gamma t\leq6$.
(b) Traces at $d=\Delta_{12}/\Gamma=\pm1,\pm2$.
At $d=+1$ the dotted trace uses the X projection
and the green dashed trace uses Gaussian pulses with
$\sigma_p=0.08/\Gamma$ (220 times, pulse center at zero).
(c) Integrated concurrence (purple, left) and contrast
for opposite detunings (green, right).}
\label{fig:5}
\end{figure*}

\begin{figure*}[!t]
\centering
\includegraphics[width=\textwidth]{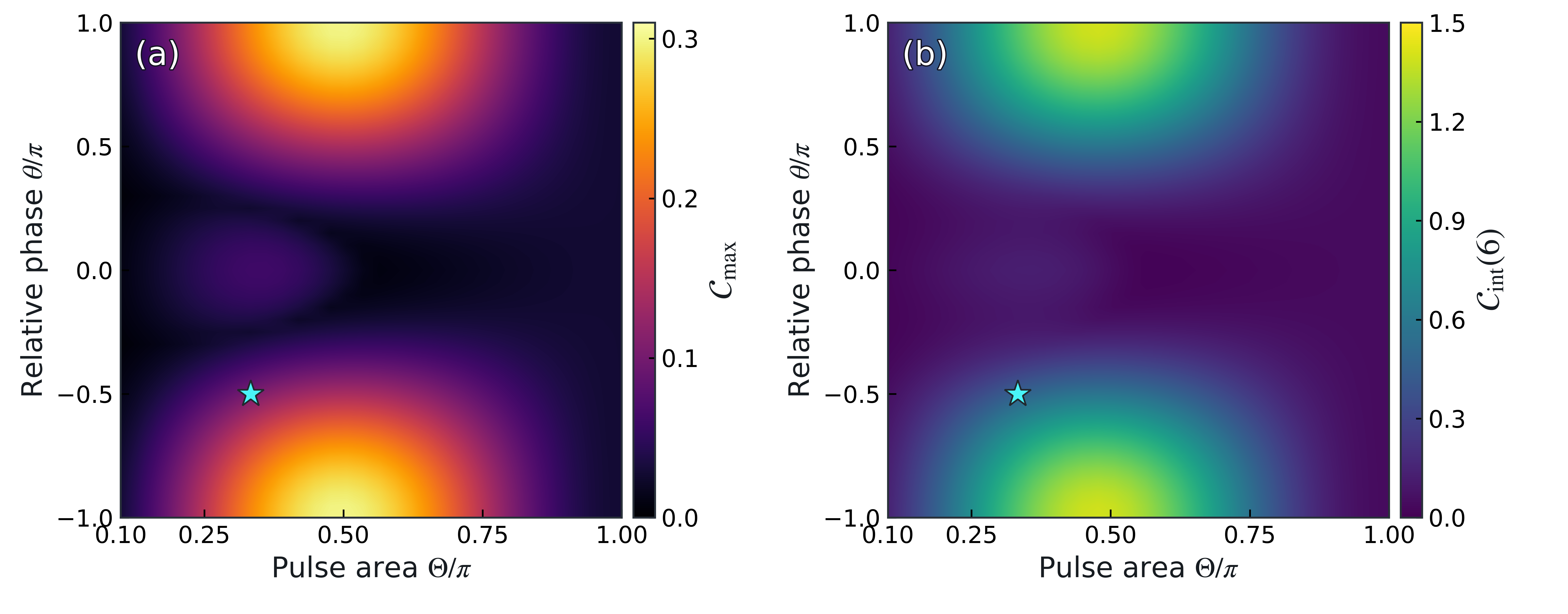}
\caption{Resonant excitation of $|gg\rangle$ by two instantaneous
pulses of equal area $\Theta$ and relative phase $\theta$.
(a) Peak concurrence $\mathcal{C}_{\max}$ and
(b) integrated concurrence $\mathcal{C}_{\mathrm{int}}(6;0)$
over six radiative lifetimes. The stars mark the operating
point $(\Theta,\theta)=(\pi/3,-\pi/2)$ used in Fig.~5.
Here $\Gamma_1=\Gamma_2=\Gamma$, $\beta_1=\beta_2=0.855$,
$\phi=0$, $\Gamma_{12}=0.855\Gamma$, and
$J=\Delta_{12}=\gamma_\phi=\sigma_{\mathrm{sd}}=0$.}
\label{fig:6}
\end{figure*}

\subsection{Dephasing and spectral diffusion}
\label{sec:Dephasing and spectral diffusion}

\subsubsection{Loss of subradiant protection}

The suppression of spontaneous emission from the
antisymmetric state in Fig.~\ref{fig:1}(a) relies on
destructive interference between the radiation fields
emitted by the two QDs. This interference requires a
well-defined relative phase between their transition
dipoles. Fluctuations in the transition frequencies
introduce phase uncertainty, thereby weakening the
destructive interference. Although local pure dephasing
preserves the excitation of an isolated QD, it modifies
the collective emission dynamics of two coupled
QDs~\cite{ref20}.

Figure~\ref{fig:4}(a) illustrates the influence of local
pure dephasing on the entanglement dynamics of the
initially antisymmetric Bell state $|\Psi^{-}\rangle$.
Dephasing induces transitions between the subradiant
and superradiant states, allowing the initially protected
excitation to decay through the rapidly emitting
superradiant channel. Consequently, the entanglement
decays more rapidly with increasing dephasing rate.
At $\Gamma t=6$, the concurrence decreases from
$0.419$ in the absence of dephasing to $0.167$ for
$\gamma_{\phi}=0.15\Gamma$ and further to $0.076$
for $\gamma_{\phi}=0.30\Gamma$.

Interestingly, dephasing can also induce entanglement
revival for the initially symmetric Bell state
$|\Psi^{+}\rangle$, as illustrated by the dashed curve
in Fig.~\ref{fig:4}(a). In this case, dephasing enables
the transfer of excitation from the superradiant state
to the subradiant state. Since these two collective
states contribute with opposite signs to the coherence
between $|eg\rangle$ and $|ge\rangle$, their
contributions cancel at $\Gamma t=1.51$, resulting in
the disappearance of entanglement.

Subsequently, the faster decay of the superradiant
component allows the subradiant contribution to
dominate, leading to a revival of entanglement.
The revived concurrence reaches a maximum of $0.032$
at $\Gamma t=2.64$. This revival occurs even in the
presence of Markovian dephasing and originates from
the interplay between dephasing-induced transitions
and the unequal decay rates of the collective states.

\subsubsection{Loss of coherence between the ground
and doubly excited states}

Figure~\ref{fig:4}(b) illustrates the influence of
pure dephasing on the entanglement dynamics of the
initial Bell state
$|\Phi^{+}\rangle=(|gg\rangle+|ee\rangle)/\sqrt{2}$.
The initial entanglement originates from the coherence
between the ground and doubly excited states.
Since both QDs contribute to this coherence, phase
fluctuations in either QD accelerate its decay.
For identical QDs, the magnitude of this coherence
evolves as [see Appendix~\ref{app:B}.3]
\begin{equation}
|\rho_{gg,ee}(t)|
=\frac{1}{2}e^{-(\Gamma+2\gamma_{\phi})t}.
\label{eq:22}
\end{equation}

For purely dispersive coupling ($\phi=\pi/2$),
the collective decay rate vanishes
($\Gamma_{12}=0$). Spontaneous emission from the
doubly excited state produces an incoherent mixture
of the two single-excitation states, $|eg\rangle$
and $|ge\rangle$, with equal statistical weights.
The coherent exchange interaction cannot generate
entanglement from this symmetric mixture.
Consequently, once the initial coherence becomes
insufficient to sustain entanglement, the two QDs
remain separable.

Increasing the dephasing rate from
$\gamma_{\phi}=0.05\Gamma$ to
$\gamma_{\phi}=0.15\Gamma$ advances the occurrence
of entanglement sudden death from $\Gamma t=1.80$
to $\Gamma t=1.20$, demonstrating the sensitivity
of the initial Bell state to local phase fluctuations. For purely dissipative coupling ($\phi=0$), the
symmetric and antisymmetric states decay at different
rates. This difference enables the development of
coherence between $|eg\rangle$ and $|ge\rangle$,
which can restore entanglement following its initial
disappearance. As shown by the dashed curve in
Fig.~\ref{fig:4}(b), for $\gamma_{\phi}=0.05\Gamma$,
entanglement sudden death occurs at $\Gamma t=2.90$,
followed by a weak revival at $\Gamma t=4.11$.

\subsubsection{Slow spectral diffusion}

Slow spectral diffusion arises from fluctuations in
the transition frequencies of the QDs over timescales
much longer than the radiative lifetime. Under this
condition, the mutual detuning remains approximately
constant during an individual emission event but
varies between successive experimental realizations.

We model the mutual detuning as
$\Delta_{12}=\Delta_0+\delta$, where $\Delta_0$
is the mean mutual detuning and $\delta$ is a
Gaussian-distributed fluctuation with zero mean and
standard deviation $\sigma_{\mathrm{sd}}$.
When the instantaneous detuning is experimentally
unresolved, the two-QD system is described by the
ensemble-averaged density matrix
\begin{equation}
\label{eq:spectral_diffusion}
\bar{\rho}(t)=
\int_{-\infty}^{\infty}
\frac{e^{-\delta^2/(2\sigma_{\mathrm{sd}}^2)}}
{\sqrt{2\pi}\sigma_{\mathrm{sd}}}
\rho(t|\Delta_0+\delta)\,d\delta.
\end{equation}

Figure~\ref{fig:4}(c) illustrates the influence of
spectral diffusion on entanglement generation
following the excitation of QD1 alone at zero mean
detuning ($\Delta_0=0$). Although coherence can be
preserved during an individual emission event,
different realizations acquire different relative
phases owing to fluctuations in the mutual detuning.
Averaging over these realizations leads to partial
cancellation of the coherence between $|eg\rangle$
and $|ge\rangle$, thereby reducing the observable
entanglement.

The maximum concurrence decreases from $0.371$ to
$0.361$, $0.322$, and $0.269$ as the spectral
diffusion width increases from
$\sigma_{\mathrm{sd}}=0$ to $0.3\Gamma$,
$0.8\Gamma$, and $1.5\Gamma$, respectively.
The corresponding time at which the concurrence
reaches its maximum shifts from $\Gamma t=1.49$
to $\Gamma t=0.78$ across this range.
This shift occurs because the relative phase
differences accumulated between individual
realizations become increasingly significant
at longer interaction times.

The dashed curve in Fig.~\ref{fig:4}(c) illustrates
the distinction between the average concurrence of
individual realizations and the concurrence of the
ensemble-averaged density matrix. Owing to the
convexity of concurrence, these quantities satisfy
\begin{equation*}
\mathcal{C}\!\left[\bar{\rho}(t)\right]
\leq
\left\langle
\mathcal{C}\!\left[\rho(t|\Delta_0+\delta)\right]
\right\rangle_{\delta}.
\end{equation*}

At $\Gamma t=2$ and
$\sigma_{\mathrm{sd}}=0.8\Gamma$, the average
concurrence of individual realizations is $0.317$,
whereas the concurrence obtained from the
ensemble-averaged density matrix is $0.267$.
This difference originates from the partial
cancellation of coherences associated with different
detunings. The concurrence of the ensemble-averaged
density matrix therefore represents the experimentally
accessible entanglement when the detuning of each
realization is unknown.

\subsection{Integrated concurrence and detuning contrast}

We numerically solve the master equation using
QuTiP ~\cite{ref21} and evaluate both concurrence
and normalized negativity from the full two-QD
density matrix. To characterize the combined influence of the
magnitude and persistence of entanglement, we
introduce the integrated concurrence. For identical
radiative decay rates, we define the dimensionless
time $u=\Gamma t$ and normalized mutual detuning
$d=\Delta_{12}/\Gamma$. The integrated concurrence
over the interval $0\leq u\leq U$ is defined as
\begin{equation}
\label{eq:integrated_concurrence}
\mathcal{C}_{\mathrm{int}}(U;d)
=\int_{0}^{U}\mathcal{C}(d,u)\,du.
\end{equation}

The integration is performed numerically using the
trapezoidal rule. In Figs.~\ref{fig:5} and
\ref{fig:6}, the integration intervals correspond
to six radiative lifetimes i.e., $\Gamma t=6$.

The maximum concurrence quantifies the largest
instantaneous entanglement attained during the
evolution, whereas the integrated concurrence
accounts for both the strength and duration of
entanglement. Consequently, a relatively weak but
long-lived entangled state can yield a larger
integrated concurrence than a strongly entangled
state that decays rapidly. The integrated concurrence
is dimensionless and can exceed unity.

To quantify the asymmetry in entanglement generation
under reversal of the mutual detuning, we introduce
the normalized detuning contrast for $d>0$ as
\begin{equation}
\label{eq:detuning_contrast}
\mathcal{A}_{U}(d)=
\frac{
\mathcal{C}_{\mathrm{int}}(U;+d)
-\mathcal{C}_{\mathrm{int}}(U;-d)}
{
\mathcal{C}_{\mathrm{int}}(U;+d)
+\mathcal{C}_{\mathrm{int}}(U;-d)}.
\end{equation}

The detuning contrast is evaluated whenever the
denominator is nonzero and satisfies
$-1\leq\mathcal{A}_{U}(d)\leq1$.
A positive value indicates preferential entanglement
generation at positive detuning, whereas a negative
value indicates preferential generation at negative
detuning. A vanishing contrast corresponds to
identical integrated concurrence for opposite
detunings of equal magnitude.

In Fig.~\ref{fig:5}(c), we evaluate
$\mathcal{A}_{6}(d)$ over six radiative lifetimes.
A contrast approaching unity indicates strong
suppression of entanglement at negative detuning.
However, a large contrast can also occur when the
absolute magnitude of entanglement is small.
Therefore, the integrated concurrence and detuning
contrast provide complementary measures of
entanglement generation and detuning selectivity.
\subsection{Phase control with two pulses}

\subsubsection{Role of the detuning sign in entanglement
generation}

Figure~\ref{fig:5} illustrates the influence of the
relative laser phase and mutual detuning on
entanglement generation when both QDs are excited
simultaneously. The two excitation pulses have equal
pulse areas $\Theta_1=\Theta_2=\pi/3$ and a relative
optical phase $\theta=-\pi/2$, while the propagation
phase is fixed at $\phi=0$. Under these conditions,
the waveguide-mediated interaction is purely
dissipative, with $\Gamma_{12}=0.855\Gamma$ and
$J=0$.

A pronounced asymmetry in entanglement generation
with respect to the sign of the mutual detuning is
observed in Fig.~\ref{fig:5}(a). In contrast to the
single-QD excitation considered in Fig.~\ref{fig:3},
simultaneous excitation of both QDs establishes a
well-defined relative phase between their optical
dipoles. Although the two QDs remain separable
immediately after the instantaneous excitation
pulses, the subsequent evolution of their relative
phase determines the interference between the
emission pathways and, consequently, the degree
of entanglement generated.

For positive detuning ($\Delta_{12}>0$), the
detuning-induced phase evolution initially drives
the two optical dipoles toward an out-of-phase
configuration, favoring destructive interference
in the waveguide. The resulting suppression of
collective emission enhances the contribution of
the subradiant state and facilitates the development
of long-lived coherence between $|eg\rangle$ and
$|ge\rangle$. Consequently, appreciable entanglement
is generated on the positive-detuning side of
resonance.

For negative detuning ($\Delta_{12}<0$), the relative
phase initially evolves toward an in-phase
configuration, favoring constructive interference
and enhanced collective emission. The excitation
is therefore rapidly dissipated before significant
entanglement can develop. This competing influence
of constructive and destructive interference
accounts for the pronounced asymmetry observed
in Fig.~\ref{fig:5}(a).

Figure~\ref{fig:5}(b) provides a quantitative
comparison of the concurrence dynamics for opposite
detunings of equal magnitude. At
$\Delta_{12}=+\Gamma$, the maximum concurrence is
$0.143$, whereas at $\Delta_{12}=-\Gamma$, it
decreases to $7.35\times10^{-4}$. Interestingly,
increasing the magnitude of the negative detuning
to $\Delta_{12}=-2\Gamma$ results in a partial
recovery of entanglement, with a maximum concurrence
of $0.0305$.

This recovery can be attributed to the faster
evolution of the relative dipole phase at larger
detunings. The two dipoles spend less time in the
configuration that favors constructive interference,
allowing entanglement to develop before the
excitation is completely dissipated. Consequently,
the strong suppression of entanglement is confined
to a limited range of negative detunings.

Reversing the relative laser phase from
$\theta=-\pi/2$ to $\theta=+\pi/2$ reverses the
detuning asymmetry, making negative detuning
favorable for entanglement generation. For in-phase
excitation ($\theta=0$), the concurrence dynamics
becomes symmetric with respect to detuning reversal.
These results demonstrate that the relative phase
of the excitation pulses provides a means of
controlling the detuning dependence of entanglement
generation in a reciprocal waveguide.

\subsubsection{Influence of pulse duration and
density-matrix coherences}

Simultaneous coherent excitation of both QDs
generates coherences between states belonging to
different excitation-number sectors. In particular,
coherences arise between the even-excitation
subspace spanned by $|gg\rangle$ and $|ee\rangle$
and the odd-excitation subspace spanned by
$|eg\rangle$ and $|ge\rangle$. These coherences
can contribute to the entanglement dynamics and
must therefore be accounted for when evaluating
the concurrence.

To examine their influence, we compare the
concurrence obtained from the full density matrix
$\rho$ with that obtained from its X-state
projection $\rho_X$, which removes the coherences
between the even- and odd-excitation subspaces.
The dotted curve in Fig.~\ref{fig:5}(b) represents
the concurrence calculated using $\rho_X$ for
$\Delta_{12}=+\Gamma$.

The X-state approximation underestimates the
concurrence, with the maximum difference $\mathcal{C}(\rho)-\mathcal{C}(\rho_X)\simeq 0.0099$
occurring at $\Gamma t=0.57$. This deviation
demonstrates the importance of retaining the
coherences generated by the excitation pulses.
Accordingly, the full density matrix is employed
for all quantitative calculations involving
pulsed excitation.

We further investigate the influence of finite
pulse duration by replacing the instantaneous
excitation pulses with Gaussian pulses of temporal
width $\sigma_p=0.08/\Gamma$, while keeping the
pulse areas and relative laser phase unchanged.
For finite-duration pulses, spontaneous emission
and detuning-induced phase evolution occur
simultaneously with the optical excitation.

As illustrated by the green dashed curve in
Fig.~\ref{fig:5}(b), at $\Delta_{12}=+\Gamma$,
the maximum concurrence increases slightly from
$0.143$ for instantaneous excitation to $0.148$
for Gaussian excitation. The relatively small
difference between the two results supports the
validity of the instantaneous-pulse approximation
for the pulse duration and detuning considered
here.

\subsubsection{Peak entanglement and detuning contrast}

The optimum detuning for entanglement generation
depends on whether the objective is to maximize
the instantaneous concurrence, the integrated
concurrence, or the detuning contrast.

As shown in Fig.~\ref{fig:5}(a), the maximum
instantaneous concurrence obtained over the
simulated parameter grid is $0.145$ at
$\Delta_{12}=0.80\Gamma$. However, the maximum
detuning contrast occurs at
$\Delta_{12}=\Gamma$, as illustrated in
Fig.~\ref{fig:5}(c).

At opposite unit detunings, the integrated
concurrences over six radiative lifetimes are
\begin{align}
\mathcal{C}_{\mathrm{int}}(6;+1)&=0.4386,\\
\mathcal{C}_{\mathrm{int}}(6;-1)&=0.0013.
\end{align}
The corresponding detuning contrast is ${A}_{6}(1)=0.994$. The near-unity contrast originates from the
strong suppression of entanglement at negative
detuning. This result demonstrates that an
appropriate combination of relative laser phase
and mutual detuning enables highly selective
entanglement generation. Interestingly, the maximum integrated concurrence
occurs closer to resonance than the maximum
instantaneous concurrence. A finer detuning scan
yields a maximum integrated concurrence of $0.586$
at $\Delta_{12}=0.436\Gamma$ over six radiative
lifetimes. 

Figure ~\ref{fig:6} shows how the pulses control collective emission at
resonance. For $\phi=0$, in-phase pulses ($\theta=0$) place this
population in the superradiant state $|\Psi^{+}\rangle$,
whereas $\theta=\pm\pi$ selects the subradiant state
$|\Psi^{-}\rangle$. The slow decay of $|\Psi^{-}\rangle$
explains why $\mathcal{C}_{\max}$ and
$\mathcal{C}_{\mathrm{int}}(6)$ both peak near
$\Theta=\pi/2$ and $\theta=\pm\pi$. At the starred point
$(\Theta,\theta)=(\pi/3,-\pi/2)$, the pulses populate the
two states equally. Positive detuning then
favors subradiance and negative detuning favors
superradiance, producing the asymmetry in Fig.~\ref{fig:5}.

A change in QD spacing alters the propagation phase $\phi$
and hence the balance between collective decay and coherent
exchange [Eq.~\eqref{eq:dissipative_dispersive}]. This can shift the relative
laser phase $\theta$ that maximizes $\mathcal{A}_{6}(d)$
at fixed $d$. As discussed in Sec.~\ref{sec:Dephasing and spectral diffusion}, Eq.~\eqref{eq:22}, pure dephasing
weakens the coherence between $|eg\rangle$ and $|ge\rangle$
during emission, while slow spectral diffusion can cause
the detuning to change sign between excitation cycles.
Both effects can reduce the contrast near resonance.

\section{Conclusion}

We have numerically investigated the generation and
control of entanglement between two waveguide-coupled
quantum dots under spontaneous emission and pulsed
excitation. The results demonstrate that collective
dissipation can generate and sustain entanglement even
in the absence of coherent exchange coupling. For an
initially localized excitation, purely dissipative
coupling yields approximately four times greater
integrated concurrence than purely dispersive coupling
over eight radiative lifetimes. We further demonstrate
that pure dephasing and spectral diffusion weaken
subradiant protection and reduce entanglement.
A key finding is that the relative phase of two
excitation pulses enables selective entanglement
generation with respect to the sign of mutual detuning. For equal pulse areas of $\pi/3$ and a relative phase
of $-\pi/2$, the detuning contrast reaches $0.994$ at
$|\Delta_{12}|=\Gamma$. While the maximum pulsed-excitation concurrence at
resonance is obtained for pulse areas close to $\pi/2$
and a relative phase of $\pi$, the optimum detuning
for sustained entanglement shifts toward resonance
with increasing observation time. These findings
establish the propagation phase, relative laser phase,
pulse area, and mutual detuning as complementary
control parameters for tailoring the generation,
persistence, and selectivity of entanglement in
waveguide-coupled quantum dots.

\phantomsection
\section*{Appendix A. Analytical concurrence plotted in Fig.~1}
\label{app:A}

We consider two identical resonant quantum dots with
individual radiative decay rate $\Gamma$ and waveguide
coupling efficiency $\beta=0.855$. We introduce the
dimensionless time $u=\Gamma t$.

The waveguide-mediated dissipative coupling between
the two quantum dots is given by
$\Gamma_{12}=\beta\Gamma\cos\phi$~\cite{ref10}.
At zero propagation phase ($\phi=0$), the coherent
exchange coupling vanishes, whereas the dissipative
coupling reduces to $\Gamma_{12}=\beta\Gamma$.

The radiative decay matrix is therefore
\[
\mathbf{K}=
\begin{pmatrix}
\Gamma & \Gamma_{12}\\
\Gamma_{12} & \Gamma
\end{pmatrix}.
\]

Diagonalizing the decay matrix using the characteristic
equation
\[
\det(\mathbf{K}-\lambda\mathbf{I})=0
\]
gives
\[
(\Gamma-\lambda)^2-\Gamma_{12}^2=0.
\]

The corresponding eigenvalues are
\[
\Gamma_\pm=\Gamma\pm\Gamma_{12}
=\Gamma(1\pm\beta),
\]
with normalized eigenvectors
\[
\mathbf{v}_\pm=\frac{1}{\sqrt{2}}
\begin{pmatrix}
1\\
\pm1
\end{pmatrix}.
\]

In the single-excitation basis
$\{|eg\rangle,|ge\rangle\}$, these eigenvectors
correspond to the symmetric and antisymmetric
collective states,
\[
|\Psi^\pm\rangle
=\frac{|eg\rangle\pm|ge\rangle}{\sqrt{2}}.
\]

The corresponding collective lowering operators are
\[
L_\pm=\frac{\sigma_1^-\pm\sigma_2^-}{\sqrt{2}}.
\]

In the rotating frame, in the absence of external driving and
pure dephasing, the density operator of the two quantum dots
obeys the master equation
\[
\frac{d\rho}{dt}
=\sum_{s=\pm}\Gamma_s
\left(
L_s\rho L_s^\dagger
-\frac{1}{2}
\left\{L_s^\dagger L_s,\rho\right\}
\right),
\]
where the collective lowering operators are
\[
L_\pm=\frac{\sigma_1^-\pm\sigma_2^-}{\sqrt{2}},
\]
with $\sigma_j^-=|g\rangle_j\langle e|$ denoting the lowering
operator of the $j$th quantum dot. These operators satisfy
\[
\begin{aligned}
L_\pm|ee\rangle&=\pm|\Psi^\pm\rangle,\\
L_\pm|\Psi^\pm\rangle&=|gg\rangle,\\
L_\pm|\Psi^\mp\rangle&=0,\\
L_\pm|gg\rangle&=0.
\end{aligned}
\]

For the initial states considered below, the density matrix
retains the X form in the ordered basis
$\{|gg\rangle,|ge\rangle,|eg\rangle,|ee\rangle\}$,
\[
\rho=
\begin{pmatrix}
p_{gg} & 0 & 0 & w\\
0 & p_{ge} & z & 0\\
0 & z^* & p_{eg} & 0\\
w^* & 0 & 0 & p_{ee}
\end{pmatrix},
\]
where $p_{ab}=\langle ab|\rho|ab\rangle$ denotes the population
of the state $|ab\rangle$, and
\[
w=\langle gg|\rho|ee\rangle,
\qquad
z=\langle ge|\rho|eg\rangle
\]
are the coherences between the corresponding states.

The concurrence of a two-qubit X state is given by
\[
\mathcal{C}
=\max\left\{0,\mathcal{C}_w,\mathcal{C}_z\right\},
\]
where
\[
\begin{aligned}
\mathcal{C}_w
&=2\left(|w|-\sqrt{p_{ge}p_{eg}}\right),\\
\mathcal{C}_z
&=2\left(|z|-\sqrt{p_{gg}p_{ee}}\right).
\end{aligned}
\]

\subsection*{A.1. Derivation of the concurrence plotted
in Fig.~1(c)}

Initially, only the first quantum dot is excited. The initial
state can be expressed as an equal superposition of the
symmetric and antisymmetric collective states,
\[
|eg\rangle=
\frac{|\Psi^+\rangle+|\Psi^-\rangle}{\sqrt{2}}.
\]

Since the emission of a photon transfers the system to the
ground state $|gg\rangle$, the unnormalized single-excitation
state can be written as
\[
|\chi(t)\rangle
=b_+(t)|\Psi^+\rangle+b_-(t)|\Psi^-\rangle.
\]

The evolution of this state prior to photon emission is
governed by
\[
\frac{d}{dt}|\chi(t)\rangle
=-\frac{1}{2}\sum_{s=\pm}
\Gamma_s L_s^\dagger L_s|\chi(t)\rangle.
\]

Using the relations
\[
\begin{aligned}
L_\pm^\dagger L_\pm|\Psi^\pm\rangle
&=|\Psi^\pm\rangle,\\
L_\pm^\dagger L_\pm|\Psi^\mp\rangle
&=0,
\end{aligned}
\]
we obtain the equations of motion for the collective-state
amplitudes,
\[
\frac{db_\pm}{dt}
=-\frac{\Gamma_\pm}{2}b_\pm.
\]

With the initial conditions $b_\pm(0)=1/\sqrt{2}$,
integration yields
\[
b_\pm(t)=\frac{1}{\sqrt{2}}e^{-\Gamma_\pm t/2}.
\]

Defining the amplitude decay factors
\[
a_\pm=e^{-\Gamma_\pm t/2}
=e^{-(1\pm\beta)u/2},
\]
the unnormalized single-excitation state becomes
\begin{equation}
|\chi\rangle=
\frac{a_+|\Psi^+\rangle+a_-|\Psi^-\rangle}
{\sqrt{2}}.
\tag{A1}
\label{eq:ivA1}
\end{equation}

Expanding the two collective states in the product basis gives
\[
\begin{aligned}
|\chi\rangle
&=\frac{a_+}{2}
\left(|eg\rangle+|ge\rangle\right)\\
&\quad+\frac{a_-}{2}
\left(|eg\rangle-|ge\rangle\right)\\
&=c_1|eg\rangle+c_2|ge\rangle,
\end{aligned}
\]
where
\begin{equation}
c_1=\frac{a_++a_-}{2},
\qquad
c_2=\frac{a_+-a_-}{2}.
\tag{A2}
\label{eq:ivA2}
\end{equation}

The emission of a photon transfers the system to
$|gg\rangle$. Tracing over the emitted electromagnetic field
therefore gives the reduced density operator
\[
\rho=|\chi\rangle\langle\chi|
+p_{gg}|gg\rangle\langle gg|,
\]
where normalization requires
\[
p_{gg}=1-|c_1|^2-|c_2|^2.
\]

In the ordered basis
$\{|gg\rangle,|ge\rangle,|eg\rangle,|ee\rangle\}$,
the density matrix takes the form
\begin{equation}
\rho=
\begin{pmatrix}
p_{gg}&0&0&0\\
0&|c_2|^2&c_2c_1^*&0\\
0&c_1c_2^*&|c_1|^2&0\\
0&0&0&0
\end{pmatrix}.
\tag{A3}
\label{eq:ivA3}
\end{equation}

Since $a_\pm$ are real, the coherence between
$|ge\rangle$ and $|eg\rangle$ is
\begin{equation}
\begin{aligned}
z=c_2c_1^*
&=\frac{(a_+-a_-)(a_++a_-)}{4}\\
&=\frac{a_+^2-a_-^2}{4}\\
&=\frac{e^{-(1+\beta)u}-e^{-(1-\beta)u}}{4}.
\end{aligned}
\tag{A4}
\label{eq:ivA4}
\end{equation}

From the density matrix, we have
\[
p_{ge}=|c_2|^2,\qquad
p_{eg}=|c_1|^2,
\qquad p_{ee}=w=0.
\]

Consequently, the two contributions to the concurrence
reduce to
\begin{equation}
\begin{aligned}
\mathcal{C}_w
&=-2\sqrt{|c_1|^2|c_2|^2}\\
&=-2|c_1c_2|\leq0,\\
\mathcal{C}_z&=2|z|.
\end{aligned}
\tag{A5}
\label{eq:ivA5}
\end{equation}

Since $\Gamma_+\geq\Gamma_-$, the coherence $z$ is
nonpositive for $u\geq0$. Taking its absolute value
and factoring out $e^{-u}$ yields
\begin{equation}
\begin{aligned}
\mathcal{C}_{eg}
&=2|z|\\
&=\frac{e^{-(1-\beta)u}-e^{-(1+\beta)u}}{2}\\
&=e^{-u}\frac{e^{\beta u}-e^{-\beta u}}{2}\\
&=e^{-u}\sinh(\beta u).
\end{aligned}
\tag{A6}
\label{eq:ivA6}
\end{equation}

At $u=0$, the symmetric and antisymmetric contributions
to the coherence cancel, giving zero initial concurrence.
Their unequal decay rates subsequently generate a nonzero
coherence between $|ge\rangle$ and $|eg\rangle$, leading
to entanglement between the two quantum dots.

\subsection*{A.2. Derivation of the concurrence plotted
in Figs.~1(b) and 1(c)}

We consider the initial state
\[
|\psi_q\rangle
=\sqrt{1-q}\,|gg\rangle+\sqrt{q}\,|ee\rangle,
\]
where $0\leq q\leq1$. The choices $q=1/2$ and $q=1$
correspond to the maximally entangled Bell state
\[
|\Phi^+\rangle
=\frac{|gg\rangle+|ee\rangle}{\sqrt{2}}
\]
in Fig.~1(b) and the doubly excited state $|ee\rangle$
in Fig.~1(c), respectively.

The initial density operator is
\[
\begin{aligned}
\rho(0)
&=|\psi_q\rangle\langle\psi_q|\\
&=(1-q)|gg\rangle\langle gg|
+q|ee\rangle\langle ee|\\
&\quad+\sqrt{q(1-q)}
\bigl(|gg\rangle\langle ee|\\
&\hspace{35mm}+|ee\rangle\langle gg|\bigr).
\end{aligned}
\]

Thus, the initial populations and coherence are
\[
\begin{aligned}
p_{ee}(0)&=q,\qquad p_{gg}(0)=1-q,\\
p_\pm(0)&=0,\qquad w(0)=\sqrt{q(1-q)}.
\end{aligned}
\]

\textit{Double-excitation population and coherence.}
Using the action of the collective lowering operators,
we obtain
\[
L_\pm^\dagger L_\pm
=|ee\rangle\langle ee|
+|\Psi^\pm\rangle\langle\Psi^\pm|.
\]

Projecting the master equation onto the doubly excited
state gives
\[
\begin{aligned}
\frac{dp_{ee}}{dt}
&=\langle ee|\dot{\rho}|ee\rangle\\
&=-(\Gamma_++\Gamma_-)p_{ee}\\
&=-2\Gamma p_{ee},
\end{aligned}
\]
where we have used
\[
\Gamma_++\Gamma_-
=\Gamma(1+\beta)+\Gamma(1-\beta)
=2\Gamma.
\]

Integrating the above equation with $p_{ee}(0)=q$
yields
\[
p_{ee}(t)=p_{ee}(0)e^{-2\Gamma t}
=qe^{-2\Gamma t}.
\]

Similarly, the coherence between $|gg\rangle$ and
$|ee\rangle$ satisfies
\[
\frac{dw}{dt}
=\langle gg|\dot{\rho}|ee\rangle.
\]

Since $L_\pm|gg\rangle=0$ and
$L_\pm^\dagger|ee\rangle=0$, only one term of the
anticommutator contributes to the evolution of $w$.
Consequently,
\[
\begin{aligned}
\frac{dw}{dt}
&=-\frac{1}{2}(\Gamma_++\Gamma_-)w\\
&=-\Gamma w.
\end{aligned}
\]

Using the initial condition $w(0)=\sqrt{q(1-q)}$,
we obtain
\[
w(t)=w(0)e^{-\Gamma t}
=\sqrt{q(1-q)}\,e^{-\Gamma t}.
\]

In terms of the dimensionless time $u=\Gamma t$,
the double-excitation population and coherence are
therefore
\begin{equation}
\begin{aligned}
p_{ee}&=qe^{-2u},\\
w&=\sqrt{q(1-q)}\,e^{-u}.
\end{aligned}
\tag{A7}
\label{eq:ivA7}
\end{equation}

\textit{Single-excitation populations.}
The first photon can be emitted through either the
symmetric or antisymmetric collective decay channel.
The corresponding transitions are
\[
|ee\rangle
\xrightarrow{\Gamma_\pm}
|\Psi^\pm\rangle
\xrightarrow{\Gamma_\pm}
|gg\rangle.
\]

The two decay channels contribute incoherently after
tracing over the emitted electromagnetic field.
The coherence between the collective states,
\[
r=\langle\Psi^+|\rho|\Psi^-\rangle,
\]
obeys
\[
\frac{dr}{dt}
=-\frac{\Gamma_++\Gamma_-}{2}r
=-\Gamma r.
\]

Since $r(0)=0$, this coherence remains zero throughout
the evolution. Defining the collective-state populations
as
\[
p_\pm=\langle\Psi^\pm|\rho|\Psi^\pm\rangle,
\]
the single-excitation block of the density operator
can therefore be written as
\begin{equation}
\begin{aligned}
\rho_1
&=p_+|\Psi^+\rangle\langle\Psi^+|\\
&\quad+p_-|\Psi^-\rangle\langle\Psi^-|.
\end{aligned}
\tag{A8}
\label{eq:ivA8}
\end{equation}

Projecting the master equation onto the collective
states gives
\[
\begin{aligned}
\frac{dp_\pm}{dt}
&=\langle\Psi^\pm|\dot{\rho}|\Psi^\pm\rangle\\
&=\Gamma_\pm p_{ee}-\Gamma_\pm p_\pm\\
&=\Gamma_\pm(p_{ee}-p_\pm).
\end{aligned}
\]

The first term describes the population transferred
from the doubly excited state through the first photon
emission. The second term describes the depletion of
the collective state through the emission of the
second photon.

Substituting $p_{ee}=qe^{-2\Gamma t}$ gives
\[
\frac{dp_\pm}{dt}+\Gamma_\pm p_\pm
=q\Gamma_\pm e^{-2\Gamma t}.
\]

Multiplying both sides by the integrating factor
$e^{\Gamma_\pm t}$, we obtain
\[
\frac{d}{dt}
\left(p_\pm e^{\Gamma_\pm t}\right)
=q\Gamma_\pm e^{-(2\Gamma-\Gamma_\pm)t}.
\]

Since
\[
\begin{aligned}
2\Gamma-\Gamma_\pm
&=2\Gamma-\Gamma(1\pm\beta)\\
&=\Gamma(1\mp\beta)\\
&=\Gamma_\mp,
\end{aligned}
\]
integration from $0$ to $t$, together with the initial
condition $p_\pm(0)=0$, yields
\[
\begin{aligned}
p_\pm(t)e^{\Gamma_\pm t}
&=q\Gamma_\pm
\int_0^t e^{-\Gamma_\mp t'}\,dt'\\
&=q\frac{\Gamma_\pm}{\Gamma_\mp}
\left(1-e^{-\Gamma_\mp t}\right).
\end{aligned}
\]

Multiplying by $e^{-\Gamma_\pm t}$ gives
\[
\begin{aligned}
p_\pm(t)
&=q\frac{\Gamma_\pm}{\Gamma_\mp}
e^{-\Gamma_\pm t}
\left(1-e^{-\Gamma_\mp t}\right)\\
&=q\frac{\Gamma_\pm}{\Gamma_\mp}
\left(e^{-\Gamma_\pm t}-e^{-2\Gamma t}\right).
\end{aligned}
\]

Substituting $\Gamma_\pm=\Gamma(1\pm\beta)$ and
$u=\Gamma t$, we obtain
\begin{equation}
p_\pm
=q\frac{1\pm\beta}{1\mp\beta}
\left(e^{-(1\pm\beta)u}-e^{-2u}\right).
\tag{A9}
\label{eq:ivA9}
\end{equation}

\textit{Evaluation of concurrence.}
In the ordered single-excitation basis
$\{|ge\rangle,|eg\rangle\}$, the projectors
onto the symmetric and antisymmetric states are
\[
|\Psi^+\rangle\langle\Psi^+|
=\frac{1}{2}
\begin{pmatrix}
1&1\\
1&1
\end{pmatrix},
\]
and
\[
|\Psi^-\rangle\langle\Psi^-|
=\frac{1}{2}
\begin{pmatrix}
1&-1\\
-1&1
\end{pmatrix}.
\]

Defining the sum and difference of the collective-state
populations as
\[
S=p_++p_-,
\qquad
D=p_+-p_-,
\]
the single-excitation block becomes
\begin{equation}
\begin{aligned}
\rho_1
&=\frac{p_+}{2}
\begin{pmatrix}
1&1\\
1&1
\end{pmatrix}
+\frac{p_-}{2}
\begin{pmatrix}
1&-1\\
-1&1
\end{pmatrix}\\
&=\frac{1}{2}
\begin{pmatrix}
S&D\\
D&S
\end{pmatrix}.
\end{aligned}
\tag{A10}
\label{eq:ivA10}
\end{equation}

The diagonal elements determine the populations of the
two single-excitation states, whereas the off-diagonal
elements determine their coherence. Using the
normalization condition
\[
p_{gg}+p_{ge}+p_{eg}+p_{ee}=1,
\]
we obtain
\begin{equation}
\begin{aligned}
p_{ge}=p_{eg}&=\frac{S}{2},\\
z&=\frac{D}{2},\\
p_{gg}&=1-qe^{-2u}-S.
\end{aligned}
\tag{A11}
\label{eq:ivA11}
\end{equation}

The complete density matrix can now be expressed as
\[
\rho=
\begin{pmatrix}
p_{gg}&0&0&w\\
0&S/2&D/2&0\\
0&D/2&S/2&0\\
w^*&0&0&p_{ee}
\end{pmatrix}.
\]

The two contributions to the X-state concurrence are
therefore
\begin{equation}
\begin{aligned}
\mathcal{C}_w
&=2\left(|w|-\sqrt{p_{ge}p_{eg}}\right)\\
&=2|w|-S,\\
\mathcal{C}_z
&=2\left(|z|-\sqrt{p_{gg}p_{ee}}\right)\\
&=|D|-2\sqrt{p_{gg}p_{ee}}.
\end{aligned}
\tag{A12}
\label{eq:ivA12}
\end{equation}

Substituting the analytical expressions for the
populations and coherences, we obtain
\begin{equation}
\begin{aligned}
\mathcal{C}_w
&=2\sqrt{q(1-q)}\,e^{-u}-S,\\
\mathcal{C}_z
&=|D|-2\sqrt{qe^{-2u}
\left(1-qe^{-2u}-S\right)},\\
\mathcal{C}_q
&=\max\{0,\mathcal{C}_w,\mathcal{C}_z\}.
\end{aligned}
\tag{A13}
\label{eq:ivA13}
\end{equation}

For $q=1/2$, corresponding to the initial Bell state
$|\Phi^+\rangle$, the contribution
$\mathcal{C}_w=e^{-u}-S$ accounts for the initial
entanglement. The slower decay of the antisymmetric
state subsequently produces a population imbalance
between the two collective states. When this imbalance
satisfies $|D|>2\sqrt{p_{gg}p_{ee}}$,
$\mathcal{C}_z$ becomes positive, resulting in the
revival of entanglement observed in Fig.~\ref{fig:1}(b).

For $q=1$, corresponding to the initially doubly
excited state $|ee\rangle$, the coherence $w$ remains
zero throughout the evolution. Consequently,
$\mathcal{C}_w=-S\leq0$, and entanglement first
appears when $|D|$ exceeds $2\sqrt{p_{gg}p_{ee}}$.
This condition explains the delayed onset of
entanglement observed in Fig.~\ref{fig:1}(c).

\section*{Appendix B. Concurrence and coherence}

\begingroup
\ifdefined\phantomsection\phantomsection\fi
\makeatletter
\def\@currentlabel{B}
\label{app:B}
\makeatother
\endgroup

We consider two identical, resonant quantum dots after the
excitation pulse. Each dot has a total radiative decay rate
$\Gamma$ and emits a fraction $\beta$ of its radiation into
the waveguide. At propagation phase $\phi$, the collective
decay rate and coherent exchange coupling are
\begin{equation}
  \Gamma_{12}=\beta\Gamma\cos\phi,
  \qquad
  J=\frac{\beta\Gamma}{2}\sin\phi.
  \tag{B1}\label{eq:B1}
\end{equation}

In the frame rotating at the common transition frequency
($\hbar=1$), the undriven master equation is
\begin{equation}
\begin{aligned}
  \dot{\rho}
  &=-i[H_0,\rho]
  +\sum_{m,n=1}^{2}K_{mn}\mathcal{D}_{mn}[\rho]\\
  &\quad+\frac{\gamma_\phi}{2}
  \sum_{m=1}^{2}
  (\sigma_m^z\rho\sigma_m^z-\rho),
\end{aligned}
\tag{B2}\label{eq:B2}
\end{equation}
where $K_{11}=K_{22}=\Gamma$,
$K_{12}=K_{21}=\Gamma_{12}$, and
\[
\begin{aligned}
  H_0&=J(\sigma_1^+\sigma_2^-
       +\sigma_2^+\sigma_1^-),\\
  \mathcal{D}_{mn}[\rho]
  &=\sigma_m^-\rho\sigma_n^+
  -\frac{1}{2}\{\sigma_n^+\sigma_m^-,\rho\}.
\end{aligned}
\]

Here $\sigma_m^-=|g\rangle_m\langle e|$,
$\sigma_m^+=(\sigma_m^-)^\dagger$, and
$\sigma_m^z=2\sigma_m^+\sigma_m^--I$.
The two dots undergo independent pure dephasing at
a rate $\gamma_\phi$ each.

\subsection*{B.1. Concurrence for a single initial excitation}

We consider the initial state $|eg\rangle$ and neglect
pure dephasing ($\gamma_\phi=0$).
Since the system initially contains a single excitation,
spontaneous emission transfers it to the ground state
$|gg\rangle$.

The unnormalized single-excitation state and the full
density operator can therefore be written as
\begin{equation}
\begin{aligned}
  |\chi(t)\rangle
  &=c_1(t)|eg\rangle+c_2(t)|ge\rangle,\\
  \rho(t)
  &=|\chi(t)\rangle\langle\chi(t)|\\
  &\quad+(1-\langle\chi(t)|\chi(t)\rangle)
  |gg\rangle\langle gg|.
\end{aligned}
\tag{B3}\label{eq:B3}
\end{equation}

Since the jump term $\sigma_m^-\rho\sigma_n^+$
contributes only to the ground-state population,
the evolution within the single-excitation subspace
is governed by
\[
\frac{d}{dt}|\chi\rangle
=
\left(
-iH_0
-\frac{1}{2}\sum_{m,n}
K_{mn}\sigma_n^+\sigma_m^-
\right)|\chi\rangle.
\]

Projecting onto $|eg\rangle$ and $|ge\rangle$, and
defining the complex coupling
\[
\kappa=\frac{\Gamma_{12}}{2}+iJ,
\]
we obtain
\begin{equation}
\frac{d}{dt}
\begin{pmatrix}
c_1\\
c_2
\end{pmatrix}
=
-\begin{pmatrix}
\Gamma/2 & \kappa\\
\kappa & \Gamma/2
\end{pmatrix}
\begin{pmatrix}
c_1\\
c_2
\end{pmatrix}.
\tag{B4}\label{eq:B4}
\end{equation}

Adding and subtracting the two coupled equations gives
\[
\frac{d}{dt}(c_1\pm c_2)
=
-\left(\frac{\Gamma}{2}\pm\kappa\right)
(c_1\pm c_2).
\]

Using the initial conditions $c_1(0)=1$ and $c_2(0)=0$,
we obtain
\[
c_1\pm c_2
=
e^{-(\Gamma/2\pm\kappa)t}.
\]

The individual probability amplitudes are therefore
\begin{equation}
\begin{aligned}
c_1(t)&=e^{-\Gamma t/2}\cosh(\kappa t),\\
c_2(t)&=-e^{-\Gamma t/2}\sinh(\kappa t).
\end{aligned}
\tag{B5}\label{eq:B5}
\end{equation}

To evaluate the concurrence, we define
$Y=\sigma_y\otimes\sigma_y$ and denote the square roots
of the eigenvalues of $\rho Y\rho^*Y$ in decreasing
order by $\lambda_i$. The two-qubit concurrence is
\[
\mathcal{C}
=
\max\{0,\lambda_1-\lambda_2-\lambda_3-\lambda_4\}.
\]

Since $Y$ exchanges $|eg\rangle$ and $|ge\rangle$
and maps $|gg\rangle$ to $-|ee\rangle$, we obtain
\[
\begin{aligned}
\lambda_1
&=|\langle\chi|Y|\chi^*\rangle|
=2|c_1c_2|,\\
\lambda_2&=\lambda_3=\lambda_4=0.
\end{aligned}
\]

Consequently, the concurrence reduces to
\[
\mathcal{C}(t)=2|c_1c_2|=2|z|,
\]
where $z=\langle ge|\rho|eg\rangle=c_2c_1^*$.

At $\phi=\pi/2$, the collective decay rate vanishes,
$\Gamma_{12}=0$, while $J=\beta\Gamma/2$.
Thus, $\kappa=iJ$.
Using $\cosh(ix)=\cos x$ and $\sinh(ix)=i\sin x$,
the probability amplitudes become
\[
\begin{aligned}
c_1(t)&=e^{-\Gamma t/2}\cos(Jt),\\
c_2(t)&=-i e^{-\Gamma t/2}\sin(Jt).
\end{aligned}
\]

Substituting these amplitudes into the concurrence
expression, we obtain
\begin{equation}
\begin{aligned}
\mathcal{C}(t)
&=2e^{-\Gamma t}|\sin(Jt)\cos(Jt)|\\
&=e^{-\Gamma t}|\sin(2Jt)|.
\end{aligned}
\tag{B6}\label{eq:B6}
\end{equation}

The oscillatory behavior originates from the coherent
exchange of excitation between the two quantum dots,
while radiative decay suppresses the amplitude of the
oscillations.

\subsection*{B.2. Initial growth of concurrence at arbitrary
propagation phase}

For an arbitrary propagation phase $\phi$, both
collective decay and coherent exchange contribute to
the entanglement dynamics.

Using the probability amplitudes obtained above, the
coherence between $|ge\rangle$ and $|eg\rangle$ is
\[
\begin{aligned}
2z
&=2c_2c_1^*\\
&=-2e^{-\Gamma t}
\sinh(\kappa t)\cosh(\kappa^*t).
\end{aligned}
\]

Using the identity
\[
2\sinh a\cosh b
=\sinh(a+b)+\sinh(a-b),
\]
together with
\[
\kappa+\kappa^*=\Gamma_{12},
\qquad
\kappa-\kappa^*=2iJ,
\]
we obtain
\[
2z=-e^{-\Gamma t}
\left[
\sinh(\Gamma_{12}t)+i\sin(2Jt)
\right].
\]

The dissipative and coherent couplings contribute to
the real and imaginary parts of the coherence,
respectively. Taking the modulus gives the exact
concurrence
\[
\mathcal{C}(t)
=e^{-\Gamma t}
\sqrt{
\sinh^2(\Gamma_{12}t)+\sin^2(2Jt)
}.
\]

At $\phi=0$, the coherent exchange coupling vanishes,
and the above expression reduces to
\[
\mathcal{C}(t)
=e^{-\Gamma t}\sinh(\beta\Gamma t).
\]

In the short-time limit $\Gamma t\ll1$, the relevant
functions can be expanded as
\[
\begin{aligned}
\sinh(\Gamma_{12}t)
&\simeq\Gamma_{12}t,\\
\sin(2Jt)&\simeq2Jt,\\
e^{-\Gamma t}&\simeq1-\Gamma t.
\end{aligned}
\]

Retaining terms up to first order in $t$ and
substituting the phase-dependent coupling coefficients,
we obtain
\begin{equation}
\begin{aligned}
\mathcal{C}(t)
&\simeq\sqrt{\Gamma_{12}^{\,2}+4J^2}\,t\\
&=\beta\Gamma t
\sqrt{\cos^2\phi+\sin^2\phi}\\
&=\beta\Gamma t.
\end{aligned}
\tag{B7}\label{eq:B7}
\end{equation}

Thus, the initial growth rate of concurrence is
independent of the propagation phase. The relative
contributions of dissipative and coherent coupling
determine the subsequent entanglement dynamics.

\subsection*{B.3. Decay of the coherence between
$|gg\rangle$ and $|ee\rangle$}

We now include pure dephasing and consider the initial
Bell state
\[
|\Phi^+\rangle
=\frac{|gg\rangle+|ee\rangle}{\sqrt{2}}.
\]

The initial density operator is
\[
\begin{aligned}
\rho(0)
=\frac{1}{2}\big(
&|gg\rangle\langle gg|
+|ee\rangle\langle ee|\\
&+|gg\rangle\langle ee|
+|ee\rangle\langle gg|
\big).
\end{aligned}
\]

We define the coherence
\[
w(t)=\langle gg|\rho(t)|ee\rangle,
\qquad
w(0)=\frac{1}{2}.
\]

To determine its time evolution, we evaluate the
$gg,ee$ matrix element of the master equation,
\[
\dot w(t)=\langle gg|\dot{\rho}(t)|ee\rangle.
\]

Since the exchange Hamiltonian satisfies
\[
H_0|gg\rangle=0,
\qquad
H_0|ee\rangle=0,
\]
its contribution to the coherence vanishes,
\[
\langle gg|[H_0,\rho]|ee\rangle=0.
\]

The radiative jump term also vanishes because
$\sigma_n^+|ee\rangle=0$, giving
\[
\langle gg|\sigma_m^-\rho\sigma_n^+|ee\rangle=0.
\]

For the anticommutator terms, we define
$A_{mn}=\sigma_n^+\sigma_m^-$.
Using
\[
\begin{aligned}
\langle gg|A_{mn}&=0,\\
A_{mn}|ee\rangle&=\delta_{mn}|ee\rangle,
\end{aligned}
\]
we obtain
\[
\begin{aligned}
\langle gg|\{A_{mn},\rho\}|ee\rangle
&=\langle gg|A_{mn}\rho|ee\rangle\\
&\quad+\langle gg|\rho A_{mn}|ee\rangle\\
&=\delta_{mn}w.
\end{aligned}
\]

The radiative contribution to the coherence decay
is therefore
\begin{equation}
\begin{aligned}
\dot w_{\mathrm{rad}}
&=-\frac{1}{2}
\sum_{m,n}K_{mn}\delta_{mn}w\\
&=-\frac{1}{2}(K_{11}+K_{22})w\\
&=-\Gamma w.
\end{aligned}
\tag{B8}\label{eq:B8}
\end{equation}

The off-diagonal decay coefficients $K_{12}$ and
$K_{21}$ do not contribute to the decay of this
coherence.

For the pure dephasing contribution, we use
\[
\begin{aligned}
\sigma_m^z|gg\rangle&=-|gg\rangle,\\
\sigma_m^z|ee\rangle&=|ee\rangle.
\end{aligned}
\]

Consequently,
\[
\begin{aligned}
\langle gg|\sigma_m^z\rho\sigma_m^z|ee\rangle
&=-\langle gg|\rho|ee\rangle\\
&=-w.
\end{aligned}
\]

Each quantum dot contributes independently to the
dephasing of the coherence. The total pure dephasing
contribution is
\begin{equation}
\begin{aligned}
\dot w_{\mathrm{deph}}
&=\frac{\gamma_\phi}{2}
\sum_{m=1}^{2}
\langle gg|
(\sigma_m^z\rho\sigma_m^z-\rho)
|ee\rangle\\
&=\frac{\gamma_\phi}{2}
\sum_{m=1}^{2}(-w-w)\\
&=-2\gamma_\phi w.
\end{aligned}
\tag{B9}\label{eq:B9}
\end{equation}

Combining the radiative and pure dephasing
contributions gives
\[
\frac{dw}{dt}
=-(\Gamma+2\gamma_\phi)w.
\]

Integrating this differential equation, we obtain
\[
w(t)=w(0)e^{-(\Gamma+2\gamma_\phi)t}.
\]

Using the initial condition $w(0)=1/2$, the magnitude
of the coherence becomes
\begin{equation}
|\rho_{gg,ee}(t)|
=\frac{1}{2}e^{-(\Gamma+2\gamma_\phi)t}.
\tag{B10}\label{eq:B10}
\end{equation}

The radiative contribution to the coherence decay rate
is half the decay rate $2\Gamma$ of the doubly excited
population. Each quantum dot contributes an additional
pure dephasing rate $\gamma_\phi$. Although this
coherence decays independently of the propagation
phase, the concurrence can still depend on $\phi$
through the populations and coherence in the
single-excitation subspace.

\section*{Acknowledgment}

P.K. acknowledges the grants (SRG/2023/000560) from ANRF (SERB) and NQM, DST, Government of India.

\subsection*{Disclosures}
The authors declare no conflicts of interest.

\subsection*{Data availability}
The data that support the findings of this study are available upon reasonable request from the authors.


\begin{thebibliography}{99}
\bibitem{ref1}
C. H. Bennett, G. Brassard, C. Cr\'epeau,
R. Jozsa, A. Peres, and W. K. Wootters,
Teleporting an unknown quantum state via dual
classical and Einstein-Podolsky-Rosen channels,
Phys. Rev. Lett. \textbf{70}, 1895 (1993).
\href{ https://doi.org/10.1103/PhysRevLett.70.1895}
{DOI: 10.1103/PhysRevLett.70.1895}.

\bibitem{ref2}
D. Main \emph{et al.},
Distributed quantum computing across an optical
network link,
Nature \textbf{638}, 383 (2025).
\href{https://doi.org/10.1038/s41586-024-08404-x}
{DOI: 10.1038/s41586-024-08404-x}.

\bibitem{ref3}
R. Raussendorf and H. J. Briegel,
A one-way quantum computer,
Phys. Rev. Lett. \textbf{86}, 5188 (2001).
\href{https://doi.org/10.1103/PhysRevLett.86.5188}
{DOI: 10.1103/PhysRevLett.86.5188}.

\bibitem{ref4}
I. Schwartz \emph{et al.},
Deterministic generation of a cluster state of
entangled photons,
Science \textbf{354}, 434 (2016).
\href{https://doi.org/10.1126/science.aah4758}
{DOI: 10.1126/science.aah4758}.

\bibitem{ref5}
A. Delteil \emph{et al.},
Generation of heralded entanglement between
distant hole spins,
Nat. Phys. \textbf{12}, 218 (2016).
\href{https://doi.org/10.1038/nphys3605}
{DOI: 10.1038/nphys3605}.

\bibitem{ref6}
R. H. Dicke,
Coherence in spontaneous radiation processes,
Phys. Rev. \textbf{93}, 99 (1954).
\href{https://doi.org/10.1103/PhysRev.93.99}
{DOI: 10.1103/PhysRev.93.99}.

\bibitem{ref7}
R. H. Lehmberg,
Radiation from an N-atom system. II. Spontaneous
emission from a pair of atoms,
Phys. Rev. A \textbf{2}, 889 (1970).
\href{https://doi.org/10.1103/PhysRevA.2.889}
{DOI: 10.1103/PhysRevA.2.889}.

\bibitem{ref8}
R. Tana\'s and Z. Ficek,
Entangling two atoms via spontaneous emission,
J. Opt. B: Quantum Semiclass. Opt. \textbf{6},
S90 (2004).
\href{https://doi.org/10.1088/1464-4266/6/3/015}
{DOI: 10.1088/1464-4266/6/3/015}.

\bibitem{ref9}
Z. Ficek and R. Tana\'s,
Dark periods and revivals of entanglement
in a two-qubit system,
Phys. Rev. A \textbf{74}, 024304 (2006).
\href{https://doi.org/10.1103/PhysRevA.74.024304}
{DOI: 10.1103/PhysRevA.74.024304}.

\bibitem{ref10}
Z. Ficek and R. Tana\'s,
Delayed sudden birth of entanglement,
Phys. Rev. A \textbf{77}, 054301 (2008).
\href{https://doi.org/10.1103/PhysRevA.77.054301}
{DOI: 10.1103/PhysRevA.77.054301}.

\bibitem{ref11}
A. Gonz\'alez-Tudela, D. Mart\'in-Cano,
E. Moreno, L. Mart\'in-Moreno, C. Tejedor,
and F. J. Garc\'ia-Vidal,
Entanglement of two qubits mediated by
one-dimensional plasmonic waveguides,
Phys. Rev. Lett. \textbf{106}, 020501 (2011).
\href{https://doi.org/10.1103/PhysRevLett.106.020501}
{DOI: 10.1103/PhysRevLett.106.020501}.

\bibitem{ref12}
C. Gonzalez-Ballestero, E. Moreno,
and F. J. Garcia-Vidal,
Generation, manipulation, and detection of
two-qubit entanglement in waveguide QED,
Phys. Rev. A \textbf{89}, 042328 (2014).
\href{https://doi.org/10.1103/PhysRevA.89.042328}
{DOI: 10.1103/PhysRevA.89.042328}.

\bibitem{ref13}
P. Lodahl, S. Mahmoodian, and S. Stobbe,
Interfacing single photons and single quantum
dots with photonic nanostructures,
Rev. Mod. Phys. \textbf{87}, 347 (2015).
\href{https://doi.org/10.1103/RevModPhys.87.347}
{DOI: 10.1103/RevModPhys.87.347}.

\bibitem{ref14}
X.-L. Chu, V. Angelopoulou, P. Lodahl,
and N. Rotenberg,
Subradiant states for two imperfect quantum
emitters coupled by a nanophotonic waveguide,
Phys. Rev. A \textbf{106}, 053702 (2022).
\href{https://doi.org/10.1103/PhysRevA.106.053702}
{DOI: 10.1103/PhysRevA.106.053702}.

\bibitem{ref15}
A. Tiranov \emph{et al.},
Collective super- and subradiant dynamics
between distant optical quantum emitters,
Science \textbf{379}, 389 (2023).
\href{https://doi.org/10.1126/science.ade9324}
{DOI: 10.1126/science.ade9324}.

\bibitem{ref16}
A. Tiranov \emph{et al.},
Supplementary materials for Ref.~\cite{ref15},
Secs.~1, 3, and 6 and Tables S2 and S3 (2023).
\href{https://doi.org/10.1126/science.ade9324}
{DOI: 10.1126/science.ade9324}.

\bibitem{ref17}
W. K. Wootters,
Entanglement of formation of an arbitrary
state of two qubits,
Phys. Rev. Lett. \textbf{80}, 2245 (1998).
\href{https://doi.org/10.1103/PhysRevLett.80.2245}
{DOI: 10.1103/PhysRevLett.80.2245}.

\bibitem{ref18}
G. Vidal and R. F. Werner,
Computable measure of entanglement,
Phys. Rev. A \textbf{65}, 032314 (2002).
\href{https://doi.org/10.1103/PhysRevA.65.032314}
{DOI: 10.1103/PhysRevA.65.032314}.

\bibitem{ref19}
S. M. Hashemi Rafsanjani and S. Agarwal,
X-matrices provide a lower bound of concurrence,
arXiv:1204.3912 (2012).
\href{https://doi.org/10.48550/arXiv.1204.3912}
{DOI: 10.48550/arXiv.1204.3912}.

\bibitem{ref20}
J. Wiercinski, E. M. Gauger, and M. Cygorek,
Phonon coupling versus pure dephasing in
the photon statistics of cooperative emitters,
Phys. Rev. Res. \textbf{5}, 013176 (2023).
\href{https://doi.org/10.1103/PhysRevResearch.5.013176}
{DOI: 10.1103/PhysRevResearch.5.013176}.

\bibitem{ref21}
N. Lambert \emph{et al.},
QuTiP 5: The Quantum Toolbox in Python,
Phys. Rep. \textbf{1153}, 1 (2026).
\href{https://doi.org/10.1016/j.physrep.2025.10.001}
{DOI: 10.1016/j.physrep.2025.10.001}.


\end{thebibliography}
\end{document}